\documentclass{article}
\usepackage[margin=1in]{geometry}
\usepackage{graphicx} 
\usepackage[dvipsnames]{xcolor}
\usepackage[normalem]{ulem} 
\usepackage{tikz}
\usepackage{tabularx}
\usepackage{booktabs}
\usepackage{amssymb}
\usepackage{amsmath, amssymb, amsthm}
\usepackage{algorithm}
\usepackage{algpseudocode}
\usepackage[normalem]{ulem}
\usepackage{tikz}
\usepackage[normalem]{ulem}
\usepackage{mathpazo}
\usetikzlibrary{patterns}

\algnewcommand\algorithmicinput{\textbf{Input:}}
\algnewcommand\algorithmicoutput{\textbf{Output:}}
\algnewcommand\Input{\item[\algorithmicinput]}
\algnewcommand\Output{\item[\algorithmicoutput]}

\usepackage{mathtools}
\usepackage{bm}
\usepackage{comment}

\definecolor{ptemerald}{HTML}{50C878}

\usepackage{enumitem}

\usepackage{hyperref}
\hypersetup{
linktocpage,
colorlinks=true,
citecolor=ptemerald, 
urlcolor=teal, 
linkcolor=Plum, 
}
\usepackage{cleveref}
\usepackage{amsfonts}
\usepackage[authoryear,round,sort&compress]{natbib}

\usepackage{NewCommand}

\newcommand{\supp}{\text{supp}}

\newcommand{\yuhao}[1]{{\color{blue} [Yuhao: #1]}}

\usepackage[most]{tcolorbox}
\newcommand{\revdel}[1]{\ifmmode\text{\color{red}\sout{\ensuremath{#1}}}\,\else{\color{red}\sout{#1}}\hspace{0.2em}\allowbreak\fi}
\newcommand{\revadd}[1]{{\color{blue}#1}}
\makeatletter
\newcommand{\revfloatcolor}[1]{%
  \let\rev@floatboxreset\@floatboxreset
  \def\@floatboxreset{\rev@floatboxreset\color{#1}}}
\makeatother

\newcounter{revisionblock}
\makeatletter
\providecommand{\theHalgorithm}{\arabic{algorithm}}
\def\theHALG@line{\theHalgorithm.\arabic{ALG@line}}

\makeatother

\title{Multiple root cause discovery via iterative residual screening} 

\author{
  Jinzhou Li\\
  \emph{National University of Singapore}
  \and
  Yuhao Wang\\
  \emph{Amazon}
  \and
  Ming Gao\\
  \emph{University of Chicago}
}

\date{}

\begin{document}

\maketitle

\begin{abstract}

    We consider the problem of discovering multiple root causes for a single interventional sample by comparing it with reference observational samples. To address this problem, we propose a new framework based on iterative residual screening. We first study the identifiability of multiple root causes under linear structural equation models. We then propose an efficient algorithm for multiple root cause discovery and examine its performance through extensive simulations. We also show that the previously proposed permutation--Cholesky method for single root cause discovery can be reformulated as a regression-based approach within this framework, thereby providing a clearer interpretation of that method. The proposed framework further allows a natural extension to nonparametric settings.
    


\end{abstract}


\section{Introduction}\label{sec:intro}

A central challenge in modern biomedical research is to identify the underlying biological factors that drive a disease. While some Mendelian disorders can be attributed to a single disease-causing gene, many complex diseases arise from the joint effects of multiple disease-causing genes. Modern genomic technologies allow researchers to identify large collections of genes and molecular variables whose behavior differs between diseased and healthy individuals. However, only a small subset of these aberrant variables correspond to the primary disease-causing factors, while the remaining abnormalities arise indirectly through downstream propagation effects. This motivates us to consider the multiple root cause discovery (RCD) problem: discovering the root causes among many aberrant variables.

In practice, root cause discovery is often required at the individual level. For example, one may wish to identify the disease-causing factors specific to a particular patient. This motivates the one-interventional-sample setting, where many observational samples are available but only a single interventional sample is observed, and the goal is to identify the root causes of that sample. 

Under a linear structural equation model (SEM) with a single root cause, this problem has been studied by \cite{li2024root} and \cite{schkoda2025root}, who show that the root cause is identifiable from the second moments of the observational distribution and the first moment of the interventional distribution. 
However, these results do not directly extend to the multiple-root-cause setting: neither the identifiability of multiple root causes nor a corresponding discovery procedure follows directly from the existing single-root-cause methods.


In this paper, we propose a new framework based on iterative regression and residual screening for discovering multiple root causes in the one-interventional-sample setting, without requiring knowledge of the causal graph or the number of root causes. We study identifiability and develop efficient discovery methods for linear SEMs, and further extend the framework to nonparametric settings. Our main contributions are as follows:
\begin{itemize}
    \item[1.] We introduce a regression perspective on root cause discovery that reinterprets the permutation-Cholesky method of \citet{li2024root} in terms of regression residuals. This new perspective clarifies how conditioning and regression can distinguish intervention targets from downstream variables and motivates our iterative residual screening method.
    \item[2.] We show that multiple root causes can be fundamentally nonidentifiable because intervention effects may cancel. Building on the regression perspective, we establish exact identifiability within the class of linear SEMs satisfying noncancellation assumptions. We prove that these assumptions fail only on a set of Lebesgue measure zero in the parameter space associated with any fixed graph and intervention support. These assumptions therefore define a generic subclass in which multiple root causes are identifiable, even when the underlying causal graph is \emph{not} identifiable.
    \item[3.] We develop an algorithm based on iterative regression and residual screening that exactly recovers the root-cause set at the population level under the stated assumptions, without requiring knowledge of the causal graph or the number of root causes. The algorithm requires \(O(p+|A|^{K+1})\) residual checks, where \(p\) is the number of variables, \(A\) is the set of marginally aberrant variables, and \(K\) is the number of root causes. Thus, the search cost grows polynomially in \(|A|\) for fixed \(K\). We also introduce greedy pre-screening to further reduce the search space.
    
    \item[4.] We develop a sample-based algorithm that assigns each variable a continuous root-cause score by aggregating evidence across search paths and screening thresholds. The scores use a standardized residual statistic that accounts for regression estimation error amplified by strong interventions. Under the stated assumptions and suitable moment and threshold conditions, we prove that the scores rank all root causes above all non-root causes with probability tending to one.

    \item[5.] We extend the framework to multiple root cause discovery in nonparametric SEMs by replacing linear residual screening with conditional-distribution comparisons. This formulation separates the search procedure from the criterion used to detect aberrancy and allows the framework to be applied beyond linear models.

\end{itemize}

\subsection{Related work}\label{sec:intro:related}

Existing root cause discovery methods can be broadly divided into two main categories. The first category consists of methods that rely on known or estimated causal graphs. When the causal graph is available, one approach is to discover root causes by detecting changes in each variable's conditional distribution given its parents, based on the invariance of causal mechanisms \citep[see, e.g.,][]{haavelmo1944probability,peters2016causal,budhathoki2022causal,li2022causal}. 
There are also methods based on causal attribution and counterfactual reasoning \citep{budhathoki2021why,nguyen2024root,quintas2024multiply,strobl2024counterfactual,nagalapatti2025robust,laurentino2026probabilities} and anomaly propagation using causal or system dependency graphs \citep{kim2013root,liu2021microhecl,assaad2023root,orchard2025root}, as well as graph-based methods that predict intervention targets \citep{tao2024deepite} or localize root causes while distinguishing measurement errors from changes in causal mechanisms \citep{suhr2026root}.

When the causal graph is unavailable, some methods first estimate it and then use the estimated graph for root cause discovery \citep{xin2023causalrca,strobl2023heteroscedastic,xie2024cloud,tonon2025radice}. Other methods infer temporal causal relationships \citep{jiang2024partial,lin2024root,han2025root} or use local causal orderings, partial causal structures, or estimated equivalence classes \citep{ikram2022root,strobl2022identifying,ikram2025root,lee2026root}. There is also work on learning causal structure and intervention targets from data collected across multiple environments \citep{eaton2007exact,rothenhaeusler2015backshift,squires2020permutation,jaber2020causal,mooij2020joint,perry2022causal,taeb2024learning}.

However, obtaining an accurate causal graph is often difficult in practice, particularly for large systems. Estimating the graph from data may require large samples \citep{evans2020model} and modeling assumptions that are difficult to verify. More fundamentally, different DAGs can induce the same observational distribution, so increasing the sample size alone does not guarantee that the underlying causal graph can be uniquely determined \citep{spirtes2000causation,pearl2009causality}.

The second category consists of methods that discover root causes without requiring the full causal graph to be known or estimated. These include methods based on precision-matrix comparisons \citep{varici2021scalable,varici2022intervention}, contrastive learning \citep{yang2024learning}, and comparisons of local conditional distributions \citep{lin2026stablerca}. Related work also considers direct detection of causal changes \citep{wang2018direct,ghoshal2019direct,malik2024identifying} and failure diagnosis through temporal correlations and distributional comparisons \citep{luo2014correlating,zeng2014mining,shan2019diagnosis,wang2020rootcause}.

The above methods require multiple interventional samples and are therefore not directly applicable to individual-level root cause discovery, where only one interventional sample is available. There is also work on root cause discovery in this one-interventional-sample setting without requiring a known or estimated causal DAG. The \textsc{Score Ordering} method of \citet{orchard2025root} uses marginal anomaly scores and provides guarantees for a single root cause under a polytree model. Related theoretical work studies the propagation of outlier scores through causal mechanisms \citep{ebtekar2025toward}. In linear SEMs, \citet{li2024root} prove identifiability of a single root cause and propose a permutation--Cholesky method. 
\citet{schkoda2025root} propose a method based on the observational precision matrix and marginal anomaly screening for discovering multiple root causes in linear SEMs, including those with cycles. However, exact recovery of multiple root causes is not guaranteed, even when the underlying graph is acyclic.

Therefore, to the best of our knowledge, the questions of identifiability and exact discovery of multiple root causes in this one-interventional-sample setting remain open. Our work addresses these questions by proving identifiability under a non-cancellation assumption and developing efficient methods for multiple root cause discovery.

\section{Problem description and notation}\label{sec:intro:prelim}

We focus on multiple root cause discovery in linear structural equation models (SEMs) with mean-shift interventions (see Section~\ref{sec:nonparam} for the extension to nonparametric SEMs). The observational and interventional data are generated by the following linear SEMs, respectively:
\begin{align} \label{eq:linearSEMobsint}
	X \leftarrow B X+ b+ \err\,,
    \quad \text{and} \quad
    X^I \leftarrow B X^I + b + \err^I + \rho\delta\,,
\end{align}
where $X, X^I, \err, \err^I \in \bbR^p$ are random vectors and $b \in \bbR^p$ is the intercept vector. 
For the population-level analysis in the following sections, we set $b=\mathbf{0}_p$ without loss of
generality (see Appendix~\ref{app:zero-intercept} for more details).
The coefficient matrix $B \in \bbR^{p \times p}$ encodes a causal directed acyclic graph (DAG) $G=(V,E)$ with node set $V=\{1,\dots,p\}=[p]$ and an edge $k\to j$ if and only if $B_{jk}\ne 0$.
The noise vectors $\err$ and $\err^I$ have the same distribution, with mean zero and diagonal covariance matrix $D_{\epsilon}\succ 0$.
The term $\rho\delta$ represents a mean-shift intervention, where the fixed vector $\delta \in \bbR^p$ specifies the intervention targets and $\rho \in \bbR\setminus\{0\}$ denotes the intervention strength.
The root causes are the intervened variables indexed by $R=\operatorname{supp}(\delta)$, with $K=|R|=\|\delta\|_0\ge 1$ denoting their number.

We also introduce the graphical notation used throughout the paper. For a node $k\in V$, let $\Pa(k)=\{j:(j,k)\in E\}$ denote its parent set, and let $\An(k)$ and $\De(k)$ denote its ancestor and descendant sets, respectively. We adopt the convention that a node is not its own ancestor but is its own descendant, so $k\notin\An(k)$ and $k\in\De(k)$. The nondescendant set is $\ND(k)=V\setminus\De(k)$. For a set $S\subseteq V$, define $\An(S)=\bigcup_{k\in S}\An(k)$, $\De(S)=\bigcup_{k\in S}\De(k)$, and $\ND(S)=V\setminus\De(S)$. A set $S$ is ancestral if $\An(S)\subseteq S$. A causal ordering (or topological ordering) of $G$ is a permutation of $V$ in which $j$ comes before $k$ for every edge $j\to k$. 
We refer to \citet{koller2009probabilistic} for further background on graphical models.

Under model~\eqref{eq:linearSEMobsint}, we are given $n$ i.i.d. observational samples $\bx_1,\bx_2,\dots,\bx_n$ of $X$ (e.g., data from normal operations or healthy individuals) and one interventional sample $\bx^I$ of $X^I$ (e.g., data from a system failure or a patient). Our goal is to identify the root-cause set $R$ by comparing $\bx^I$ with the observational samples $\bx_1,\bx_2,\dots,\bx_n$.



\section{A regression perspective on the permutation-Cholesky-based method}\label{sec:reg}

Before introducing our main results and methods, we first consider the special case of a single root cause (\(K=1\) in model~\eqref{eq:linearSEMobsint}) to motivate our approach. \citet{li2024root} proved that the root cause is identifiable in this case and proposed a method based on variable permutations and Cholesky decomposition. Here, we provide a new perspective on their method in terms of regression. This regression perspective provides the starting point for our main results and methods for multiple root causes (\(K>1\)) in the subsequent sections.

We first briefly review the result and method of \citet{li2024root} in the population setting. Their approach is based on the following quantity:
\begin{align} \label{def:xi}
    \xi=L_X^{-1}(\mu_{X^I}-\mu_X) =L_X^{-1}\mu_{X^I},
\end{align}
where $L_X$ is the lower-triangular Cholesky factor of $\Sigma=\Cov(X)$, $\mu_{X^I}=\E[X^I]$, and $\mu_X= \E[X] = \mathbf{0}_p$ follows from the assumption $b=\mathbf{0}_p$ made without loss of generality in Section~\ref{sec:intro:prelim}.

They proved that the corresponding $\xi$ has exactly one nonzero entry corresponding to the true root cause if and only if the parents of the root cause come before it and its descendants come after it in the ordering.
Based on this result, they proposed the following root cause discovery method:
for each $i\in[p]\backslash\ND(r)$, consider a variable ordering of the form $(\ND(r), i, [p]\backslash(\ND(r)\cup\{i\}))$ and compute the corresponding $\xi$, then identify the root cause as the variable corresponding to its nonzero entry if \(\xi\) has exactly one nonzero entry.
Note that $\ND(r)$ consists of all non-aberrant variables and can therefore be determined without knowing the true root cause $r$, and the ordering satisfies the above requirement when $i=r$.

The above results, however, rely heavily on linear algebraic arguments and therefore offer limited intuition about why the method identifies the root cause and how it can be extended to efficiently discover multiple root causes or to nonparametric settings.
Motivated by the connection between Cholesky decomposition and linear regression \citep{pourahmadi1999joint, pourahmadi2011covariance}, we develop a new regression-based perspective of the method in \citet{li2024root}.

To provide some intuition, we first consider the case where $(1,2,\dots,p)$ is a valid causal ordering. In this case, $B$ is strictly lower-triangular, and hence we have $L_X=(I-B)^{-1}D_{\err}^{1/2}$. Note that $B_{kj}$ is the coefficient of $X_j$ in the population linear regression of $X_k$ on its predecessors $X_1,\dots,X_{k-1}$. We can therefore write
\[
\xi = L_{X}^{-1} \mu_{X^{I} } = D_{\err}^{-1/2} (I - B) \mu_{X^{I}}.
\]
Hence, its $k$-th element is
\[
\xi_k =
\frac{1}{\sqrt{D_{kk}}}
\left( 
(\mu_{X^{I}})_{k} - 
\sum_{j < k} B_{k,j} (\mu_{X^{I}})_{j}
\right).
\]
For $k=1$, the sum is empty and taken to be zero.
Thus, $\xi$ can be interpreted as a vector of scaled regression residuals evaluated at the interventional mean, where each variable is regressed on those before it in the ordering under the observational distribution.

This regression residual interpretation holds for any ordering of the variables, not necessarily a valid causal ordering, as shown in Theorem~\ref{thm:CholeskyEquiResidual}.
\begin{theorem}\label{thm:CholeskyEquiResidual}
Let $X=(X_1,\dots,X_p)$ be arbitrarily ordered (not necessarily a causal ordering).
For $\xi=L_X^{-1}\mu_{X^I}$ defined in \eqref{def:xi}, we have
\[
    \xi=\widetilde D(\mu_{X^I}-\wtB\mu_{X^I}),
\]
where $\widetilde D\succ0$ is a diagonal matrix and $\wtB\in\bbR^{p\times p}$ is strictly lower triangular, with $\wtB_{k,[k-1]} = \Sigma_{k,[k-1]}\Sigma_{[k-1],[k-1]}^{-1}$ for $k \geq 2$, and all other entries zero.
\end{theorem}
By definition, the entries of $\wtB_{k,[k-1]}$ are exactly the population linear regression coefficients of $X_k$ on preceding variables $X_1,\dots,X_{k-1}$ under the observational distribution.
Since $\widetilde D$ is diagonal with positive entries, $\xi$ and the regression residual vector $\mu_{X^I}-\wtB\mu_{X^I}$ have the same support.

This connection gives a regression interpretation of the method of \citet{li2024root}: under a suitable ordering, the aberrancy of every variable except the root cause can be explained by the variables before it, whereas the root cause's aberrancy remains unexplained. Here, we assess whether aberrancy is explained through the residual from the observational regression on all preceding variables, evaluated at the interventional mean.
Specifically, for each candidate $i\in[p]\backslash\ND(r)$, consider a variable ordering of the form $(\ND(r),i,[p]\backslash(\ND(r)\cup\{i\}))$.
The non-aberrant variables have zero residuals, since their interventional means and those of their predictors are zero.
The candidate $X_i$ has a nonzero residual, since its interventional mean is nonzero while its predictors are all non-aberrant.
If $i=r$, the residuals of all remaining variables are zero because including the root cause among their predictors regresses out the intervention effects from the root cause.
Hence, only the true root cause has a nonzero residual, corresponding to exactly one nonzero entry in $\xi$ at the root cause.
If $i\neq r$, the true root cause also has a nonzero residual, since its intervention-induced aberrancy cannot be fully explained by the preceding variables. Thus, both the candidate and the true root cause have nonzero residuals, corresponding to at least two nonzero entries in $\xi$. 

The regression perspective shows how intervention effects are reflected in the residuals. In particular, the method of \citet{li2024root} can be understood as excluding variables in two steps. First, non-aberrant variables are excluded as root cause candidates. Then, the remaining variables other than the root cause are excluded once their aberrancy is explained through regression. 
This suggests the idea of discovering root causes iteratively, using candidate root causes as predictors and excluding other variables whose aberrancy is explained by these regressions.
We build on this idea in the next section to develop a new method for discovering multiple root causes.

\section{Identifiability of multiple root causes and an efficient algorithm} \label{sec:mrca}

In this section, we study the identifiability and discovery of multiple root causes in the population setting. 
Specifically, we first show that the multiple-root-cause case is more involved than the single-root-cause case because identifiability no longer holds in general without additional assumptions.
Then, building on the regression perspective introduced in Section~\ref{sec:reg}, we prove that multiple root causes are identifiable under a non-cancellation assumption and propose an efficient algorithm for multiple root cause discovery.

\subsection{Multiple root causes are not identifiable in general}\label{sec:mrca:ident}
In the single-root-cause case, identifiability holds without additional assumptions. However, this is no longer true for multiple root causes, as illustrated by the following example.
\begin{example}\label{ex:dfct}
Consider two linear Gaussian SEMs with opposite causal directions.
For $a\neq0$, their observational and interventional models are given below,
with lightning symbols marking the root causes.
\[
\begin{array}{c@{\quad}c@{\quad}l@{\quad}l}
 & & \text{Observational} & \text{Interventional}\\[6pt]
\text{Model 1}
&
\begin{tikzpicture}[baseline=(x1.base)]
    \node (x1) at (0,0) [circle,draw,inner sep=2pt] {$X_1$};
    \node (x2) at (1.3,0) [circle,draw,inner sep=2pt] {$X_2$};
    \draw[->,thick] (x1) -- (x2);
    \foreach \v in {x1,x2} {
        \begin{scope}[shift={(\v.north)}]
            \fill (0.06,0.48) -- (-0.10,0.24) -- (0,0.24)
                -- (-0.06,0.05) -- (0.13,0.31) -- (0.02,0.31)
                -- cycle;
        \end{scope}
    }
\end{tikzpicture}
&
\left\{
\begin{aligned}
    X_1&\leftarrow\epsilon_1\\
    X_2&\leftarrow\tfrac{1}{\sqrt{2}}X_1+\epsilon_2
\end{aligned}
\right.
&
\left\{
\begin{aligned}
    X_1^I&\leftarrow\epsilon_1^I+a\\
    X_2^I&\leftarrow\tfrac{1}{\sqrt{2}}X_1^I+\epsilon_2^I
                    -\tfrac{a}{\sqrt{2}}
\end{aligned}
\right.
\\[12pt]
\text{Model 2}
&
\begin{tikzpicture}[baseline=(x1.base)]
    \node (x1) at (0,0) [circle,draw,inner sep=2pt] {$\widetilde X_1$};
    \node (x2) at (1.3,0) [circle,draw,inner sep=2pt] {$\widetilde X_2$};
    \draw[<-,thick] (x1) -- (x2);
    \begin{scope}[shift={(x1.north)}]
        \fill (0.06,0.48) -- (-0.10,0.24) -- (0,0.24)
            -- (-0.06,0.05) -- (0.13,0.31) -- (0.02,0.31)
            -- cycle;
    \end{scope}
\end{tikzpicture}
&
\left\{
\begin{aligned}
    \widetilde X_1&\leftarrow\tfrac{1}{\sqrt{2}}\widetilde X_2
                             +\widetilde\epsilon_1\\
    \widetilde X_2&\leftarrow\widetilde\epsilon_2
\end{aligned}
\right.
&
\left\{
\begin{aligned}
    \widetilde X_1^I&\leftarrow\tfrac{1}{\sqrt{2}}\widetilde X_2^I
                               +\widetilde\epsilon_1^I+a\\
    \widetilde X_2^I&\leftarrow\widetilde\epsilon_2^I
\end{aligned}
\right.
\end{array}
\]
The noise terms within each model are independent, mean-zero Gaussian variables with $\Var(\epsilon_1)=\Var(\widetilde\epsilon_2)=1$ and $\Var(\epsilon_2)=\Var(\widetilde\epsilon_1)=1/2$. The interventional noise vectors have the same distributions as their observational counterparts.
It follows that both models have the same observational distribution $\mathcal N(\mathbf{0}_2,\Sigma)$, where
$\Sigma=\left[\begin{smallmatrix} 1&1/\sqrt{2}\\1/\sqrt{2}&1 \end{smallmatrix}\right]$,
and the same interventional distribution $\mathcal N((a,0)^\top,\Sigma)$.
This happens because, in Model 1, the direct intervention on $X_2$ cancels the intervention effect from $X_1$, leaving the mean of $X_2$ unchanged, while in Model 2 only $\widetilde X_1$ is intervened on.
The two models thus have identical distributions despite having different root-cause sets, namely $R=\{1,2\}$ in Model 1 and $\widetilde R=\{1\}$ in Model 2.
Therefore, the observational and interventional distributions do not uniquely determine the root-cause set, so the root causes are not identifiable.
\end{example}


The non-identifiability in Example~\ref{ex:dfct} extends to any two distinct Markov equivalent DAGs. It is well known that linear Gaussian SEMs with different DAGs can induce the same observational distribution \citep{chickering2002optimal}. The following proposition shows that their interventional distributions can also be identical even when their root-cause sets differ.
\begin{proposition}\label{prop:dfct}
Let $G$ and $\widetilde G$ be two different Markov equivalent DAGs
on $[p]$. Then there exist linear Gaussian SEM parametrizations of
model~\eqref{eq:linearSEMobsint} on $G$ and $\widetilde G$
such that, for any common intervention strength $\rho\neq0$,
the two models have different root-cause sets but identical
observational and interventional distributions. 
\end{proposition}


\subsection{Identifiability of multiple root causes under a non-cancellation assumption}\label{sec:mrca:ident}



Proposition~\ref{prop:dfct} shows that multiple root cause discovery is fundamentally more difficult than single root cause discovery and that additional assumptions are necessary for identifiability.
In Example~\ref{ex:dfct}, non-identifiability arises because cancellation removes the aberrancy of a root cause. This motivates ruling out such cancellation.
In addition, the regression perspective introduced in Section~\ref{sec:reg} suggests that residual means are crucial for identification.
Motivated by these observations, we introduce the following assumption, where $\beta_{r\mid C}=\Sigma_{CC}^{-1}\Sigma_{Cr}$ denotes the population linear regression coefficient vector of $X_r$ on $X_C$ under the observational distribution for nonempty $C$.

\begin{assumption}\label{ass:RCalwaysAberrant-linear}
For each root cause $r\in R$ and every set $C\subseteq[p]\setminus\{r\}$, we have $M_{r\mid C}\neq0$,
where $M_{r\mid C}=(\mu_{X^I})_r-\beta_{r\mid C}^{\top}(\mu_{X^I})_C$ for nonempty $C$, and $M_{r\mid\emptyset}=(\mu_{X^I})_r$.
\end{assumption}

Assumption~\ref{ass:RCalwaysAberrant-linear} requires each root cause to be marginally aberrant, as reflected by a shift in its marginal mean, and to retain a nonzero mean residual after regression on any subset of the other variables.
This rules out cases in which a root cause's aberrancy vanishes due to cancellation or can be fully explained by other variables through the observational regressions.
This assumption is mild in the sense that, as will be shown in Proposition~\ref{prop:measure-zero}, it fails only on a set of Lebesgue measure zero within each fixed graph and intervention-support parameter space.
Under this assumption, the root-cause set is identifiable, as shown in the following theorem.

\begin{theorem}\label{thm:ident}
Under Assumption~\ref{ass:RCalwaysAberrant-linear}, the root-cause set $R$ is identifiable from $\Sigma=\Cov(X)$ and $\mu_{X^I}$.
\end{theorem}
This result implies that identifiability of the root causes does not require identifiability of the underlying causal DAG.
The proof of this theorem suggests identifying the root causes by considering all variable orderings. For each ordering, we regress each variable on those before it under the observational distribution and evaluate the residuals at the interventional mean.
Assumption~\ref{ass:RCalwaysAberrant-linear} guarantees that every root cause has a nonzero residual under any ordering, while a causal ordering yields nonzero residuals exactly at the root causes. Hence, the smallest set of variables with nonzero residuals across all orderings is the root-cause set.
This gives a method for identifying the root causes by searching over all $p!$ orderings.
However, this brute-force search is computationally infeasible for large $p$, so we propose a more efficient method in the next subsection.

\subsection{An efficient algorithm for multiple root cause discovery}\label{sec:mrca:algo}

\begin{algorithm}[t]
    \caption{Multiple linear RCD via iterative regression and residual screening (population version)}
	\label{alg:RCD_resi_multirc}
	\begin{algorithmic}[1]
    \small
    \Input The observational and interventional means $\mu_X,\mu_{X^{I}}$, and the observational covariance matrix $\Sigma$.
		\Output A root-cause set.
		
		\State Let $A = \{ i \in [p] : (\mu_{X^{I}})_i \neq (\mu_X)_i \}$ and $N = [p] \setminus A$.
		\If{$|A| \leq 1$}
		\State \Return $A$. \Comment{No root cause if $A=\emptyset$, otherwise the only aberrant variable is the root cause.}
		\EndIf
        \State $\mathcal F_1\gets \{(\{k\},N\cup\{k\},A\setminus\{k\}):k\in A\}$.
		\For{$\ell = 1, \dots, p-1$}
		\State Initialize $\mathcal{F}_{\ell+1} \gets \emptyset$.
		\For{$(R_{\cur}, C_{\cur}, D_{\cur}) \in \mathcal{F}_\ell$}
        \If{$D_{\cur} = \emptyset$}
        \State \Return $R_{\cur}$.  \Comment{The last unexplained aberrant variable was added into $R_{\cur}$ in the previous iteration.}
        \EndIf
		\State Compute the regression coefficient matrix
		$\beta_{D_{\cur}\mid C_{\cur}} = \Sigma_{C_{\cur} C_{\cur}}^{-1}\Sigma_{C_{\cur} D_{\cur}}$.
		\State Compute the residual mean vector
		$M_{\cur} = (\mu_{X^{I}})_{D_{\cur}} - \beta_{D_{\cur}\mid C_{\cur}}^{\top}(\mu_{X^{I}})_{C_{\cur}}$.
		\State Define $A_{\cur} = \{ (D_{\cur})_t: t \in [|D_{\cur}|],\ (M_{\cur})_t \neq 0 \}$ and
		$N_{\cur} = D_{\cur} \setminus A_{\cur}$.
		\If{$A_{\cur} = \emptyset$}
		\State \Return $R_{\cur}$. \Comment{All aberrancy has been explained, so $R_{\cur}$ is the root cause set.}
		\EndIf
		\For{$k \in A_{\cur}$}
        \State $\mathcal{F}_{\ell+1} \gets \mathcal{F}_{\ell+1} \cup \{(R_{\cur} \cup \{k\}, C_{\cur} \cup N_{\cur} \cup \{k\}, A_{\cur} \setminus \{k\})\}$.
		\EndFor
		\EndFor
		\EndFor
        \State \Return $[p]$. \Comment{No variable's aberrancy can be explained by the others, so all variables are root causes.}
	\end{algorithmic}
\end{algorithm}

To reduce the search over all variable orderings, we propose an algorithm that searches over sequences of candidate root causes through iterative regression and residual screening, building on the observation that a variable with zero residual mean cannot be a root cause under Assumption~\ref{ass:RCalwaysAberrant-linear}.
In particular, variables with zero residual means are screened out without enumerating their relative orderings, while the search branches only over variables whose aberrancy remains unexplained. This can substantially reduce the search space.

The algorithm is summarized in Algorithm~\ref{alg:RCD_resi_multirc}. We describe its steps below and then illustrate them with a concrete example.
The algorithm first forms the set $N$ of non-aberrant variables whose observational and interventional means coincide and treats the remaining variables $A=[p]\setminus N$ as root cause candidates.
Each candidate initializes a search state. At each state, $R_{\cur}$ is the current candidate root-cause set, $C_{\cur}$ is the current conditioning set containing the selected candidates and all previously screened-out variables, and $D_{\cur}=[p]\setminus C_{\cur}$ is the remaining response set whose aberrancy is to be checked.

To check the variables in $D_{\cur}$, we regress $X_{D_{\cur}}$ on $X_{C_{\cur}}$ under the observational distribution and evaluate the residuals at the interventional mean. Variables with zero residual means are regarded as explained and form the newly explained set $N_{\cur}$, while those with nonzero residual means are regarded as unexplained and form the current aberrant set $A_{\cur}$. These unexplained variables are candidates for additional root causes. 
For each candidate in $A_{\cur}$, the algorithm creates a new branch by adding it to $R_{\cur}$ and adding both the candidate and $N_{\cur}$ to $C_{\cur}$. The other variables in $A_{\cur}$ form the response set to be checked next. 

Repeating this regression-and-screening step gives rise to search paths of the form
\begin{align}\label{eq:path}
(N,r_1,N_1,r_2,N_2,\ldots,r_{\widehat K},N_{\widehat K}),
\end{align}
where $r_\ell$ is the candidate root cause added to $R_{\cur}$ at step $\ell$, $N_\ell$ contains the variables screened out after the corresponding regression-and-screening step, and $\widehat K$ is the number of selected candidates along the path. 
A path terminates when no unexplained response variables remain. The search proceeds breadth first, processing states with fewer selected candidates before those with more. Thus, the first terminal path contains the fewest selected candidates among all terminal paths, and the algorithm returns the current candidate root-cause set $R_{\cur} = \{r_1,\dots,r_{\widehat K}\}$ along this path.



\begin{remark}
The modular design of Algorithm~\ref{alg:RCD_resi_multirc} allows the criterion for checking aberrancy to be adapted while retaining the same iterative regression and residual screening framework. In particular, the residual-mean criterion can be replaced by a suitable criterion that compares the observational and interventional distributions of $X_{D_{\cur}}$ after accounting for $X_{C_{\cur}}$. This flexibility allows us to extend the framework to nonparametric settings, as discussed in Section~\ref{sec:nonparam}.
\end{remark}
%



We provide Example~\ref{ex:dfct} as a concrete illustration of how Algorithm~\ref{alg:RCD_resi_multirc} works.
\begin{example}\label{ex:algorithm-demo}
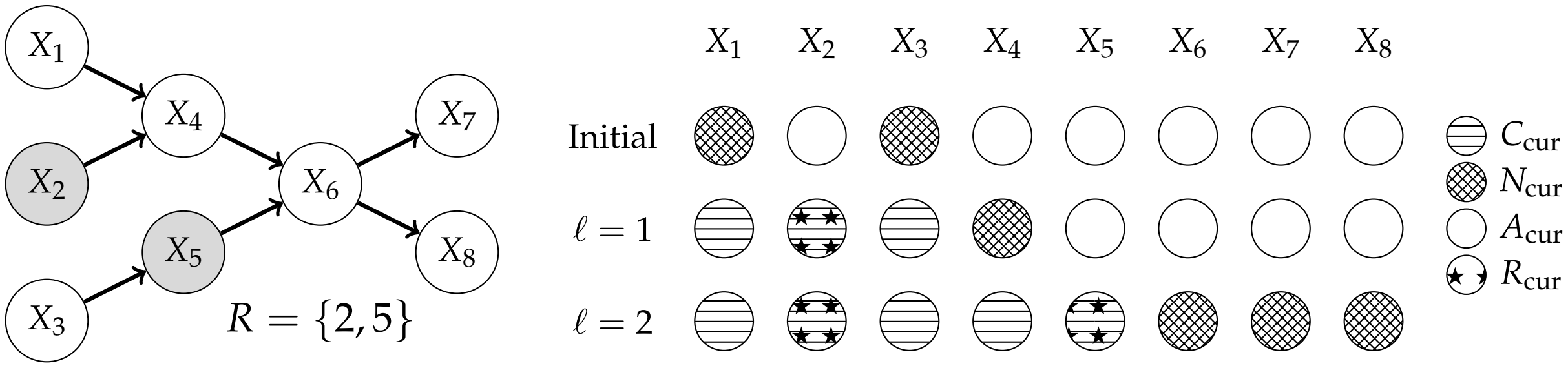
\begin{figure}[htbp]
    \centering
    \begin{minipage}{0.35\textwidth}
        \centering
        \begin{tikzpicture}[scale=0.7]
          \node (1) at (0,2) [circle,draw] {$X_1$};
          \node (2) at (0,0) [circle,draw,fill=gray!30] {$X_2$};
          \node (3) at (0,-2) [circle,draw] {$X_3$};
          \node (4) at (2,1) [circle,draw] {$X_4$};
          \node (5) at (2,-1) [circle,draw,fill=gray!30] {$X_5$};
          \node (6) at (4,0) [circle,draw] {$X_6$};
          \node (7) at (6,1) [circle,draw] {$X_7$};
          \node (8) at (6,-1) [circle,draw] {$X_8$};
          \node at (4,-2) [font=\large] {$R=\{2,5\}$};
        
          \draw[->,very thick] (1) -- (4);
          \draw[->,very thick] (2) -- (4);
          \draw[->,very thick] (3) -- (5);
          \draw[->,very thick] (4) -- (6);
          \draw[->,very thick] (5) -- (6);
          \draw[->,very thick] (6) -- (7);
          \draw[->,very thick] (6) -- (8);
        \end{tikzpicture}
    \end{minipage}
    \hfill
    \begin{minipage}{0.64\textwidth}
        \centering
        \begin{tikzpicture}[scale=0.95]
          \node (st0) at (0.3,2) {Initial};
          \node (st1) at (0.3,1) {$\ell=1$};
          \node (st2) at (0.3,0) {$\ell=2$};

          \node (x1) at (1.5,3) {$X_1$};
          \node (x2) at (2.5,3) {$X_2$};
          \node (x3) at (3.5,3) {$X_3$};
          \node (x4) at (4.5,3) {$X_4$};
          \node (x5) at (5.5,3) {$X_5$};
          \node (x6) at (6.5,3) {$X_6$};
          \node (x7) at (7.5,3) {$X_7$};
          \node (x8) at (8.5,3) {$X_8$};

          \node (st0x1) at (1.5,2) [circle,draw,minimum size=.6cm,pattern=crosshatch] {};
          \node (st0x2) at (2.5,2) [circle,draw,minimum size=.6cm] {};
          \node (st0x3) at (3.5,2) [circle,draw,minimum size=.6cm,pattern=crosshatch] {};
          \node (st0x4) at (4.5,2) [circle,draw,minimum size=.6cm] {};
          \node (st0x5) at (5.5,2) [circle,draw,minimum size=.6cm] {};
          \node (st0x6) at (6.5,2) [circle,draw,minimum size=.6cm] {};
          \node (st0x7) at (7.5,2) [circle,draw,minimum size=.6cm] {};
          \node (st0x8) at (8.5,2) [circle,draw,minimum size=.6cm] {};

          \node (st1x1) at (1.5,1) [circle,draw,minimum size=.6cm,pattern=horizontal lines] {};
          \node (st1x2) at (2.5,1) [circle,draw,minimum size=.6cm,pattern=horizontal lines] {};
          \node at (2.5,1) [circle,minimum size=.6cm,pattern=fivepointed stars] {};
          \node (st1x3) at (3.5,1) [circle,draw,minimum size=.6cm,pattern=horizontal lines] {};
          \node (st1x4) at (4.5,1) [circle,draw,minimum size=.6cm,pattern=crosshatch] {};
          \node (st1x5) at (5.5,1) [circle,draw,minimum size=.6cm] {};
          \node (st1x6) at (6.5,1) [circle,draw,minimum size=.6cm] {};
          \node (st1x7) at (7.5,1) [circle,draw,minimum size=.6cm] {};
          \node (st1x8) at (8.5,1) [circle,draw,minimum size=.6cm] {};

          \node (st2x1) at (1.5,0) [circle,draw,minimum size=.6cm,pattern=horizontal lines] {};
          \node (st2x2) at (2.5,0) [circle,draw,minimum size=.6cm,pattern=horizontal lines] {};
          \node at (2.5,0) [circle,minimum size=.6cm,pattern=fivepointed stars] {};
          \node (st2x3) at (3.5,0) [circle,draw,minimum size=.6cm,pattern=horizontal lines] {};
          \node (st2x4) at (4.5,0) [circle,draw,minimum size=.6cm,pattern=horizontal lines] {};
          \node (st2x5) at (5.5,0) [circle,draw,minimum size=.6cm,pattern=horizontal lines] {};
          \node at (5.5,0) [circle,minimum size=.6cm,pattern=fivepointed stars] {};
          \node (st2x6) at (6.5,0) [circle,draw,minimum size=.6cm,pattern=crosshatch] {};
          \node (st2x7) at (7.5,0) [circle,draw,minimum size=.6cm,pattern=crosshatch] {};
          \node (st2x8) at (8.5,0) [circle,draw,minimum size=.6cm,pattern=crosshatch] {};

          \node (lg1) at (9.5,2) [circle,draw,minimum size=.4cm,pattern=horizontal lines] {};
          \node (lg2) at (9.5,1.5) [circle,draw,minimum size=.4cm,pattern=crosshatch] {};
          \node (lg3) at (9.5,1) [circle,draw,minimum size=.4cm] {};
          \node (lg4) at (9.5,0.5) [circle,draw,minimum size=.4cm,pattern=fivepointed stars] {};
          \node at (10.2,2) {$C_{\cur}$};
          \node at (10.2,1.5) {$N_{\cur}$};
          \node at (10.2,1) {$A_{\cur}$};
          \node at (10.2,0.5) {$R_{\cur}$};
          
        \end{tikzpicture}
    \end{minipage}
    \caption{Left: An eight-node DAG with the root causes $R=\{2,5\}$ shaded. Right: One successful search path of Algorithm~\ref{alg:RCD_resi_multirc}, starting with marginal screening and then selecting $r_1=2$ and $r_2=5$. Fill patterns indicate the roles of the variables at each step. Since $R_{\cur}\subseteq C_{\cur}$, nodes $X_2$ and $X_5$ are marked with both patterns once added to $R_{\cur}$.}
    \label{fig:demo}
\end{figure}
Consider the eight-node SEM in Figure~\ref{fig:demo} with root causes $R=\{2,5\}$ (shaded). We illustrate one successful search path of Algorithm~\ref{alg:RCD_resi_multirc}. Initially, $X_1$ and $X_3$ have zero marginal means and are screened out, giving $N=\{1,3\}$. The remaining variables are either root causes or their descendants and have nonzero marginal means under the stated assumptions. They are therefore treated as root cause candidates.
Consider the branch that selects $r_1=2$ in Step 1, giving the conditioning set $C_1=\{1,2,3\}$. Regression on $X_{C_1}$ yields a zero residual mean for $X_4$, as the intervention effect from $X_2$ is regressed out. Thus, $N_1=\{4\}$. The residual means of $X_5,X_6,X_7,X_8$ remain nonzero because the intervention at $X_5$ has not been accounted for. If this branch then selects $r_2=5$ in Step 2, the conditioning set becomes $C_2=\{1,2,3,4,5\}$. Regression on $X_{C_2}$ yields zero residual means for $X_6,X_7,X_8$, giving $N_2=\{6,7,8\}$. No unexplained response variables remain, so the path terminates with $R_{\cur}=\{2,5\}=R$.
In the notation of~\eqref{eq:path}, this successful path is $(N,r_1,N_1,r_2,N_2)=\big(\{1,3\},2,\{4\},5,\{6,7,8\}\big)$.
\end{example}

We now discuss the validity of Algorithm~\ref{alg:RCD_resi_multirc}. Recall that screening out a variable has two consequences: it is excluded as a root cause candidate and added to the conditioning set for subsequent regressions. Assumption~\ref{ass:RCalwaysAberrant-linear} guarantees that a true root cause retains a nonzero residual mean and is therefore never screened out. However, cancellation may still give a zero residual mean to a variable that is not a root cause but is a descendant of a remaining root cause. This variable can then be screened out and added to the conditioning set prematurely. Conditioning on it may prevent other variables that are not root causes from being screened out even after all true root causes have been added to $R_{\cur}$. Thus, retaining all true root causes does not by itself guarantee exact recovery. 
To illustrate this issue, we provide a concrete example in Appendix~\ref{app:algorithm-failure-without-ass2} in which Assumption~\ref{ass:RCalwaysAberrant-linear} holds but Algorithm~\ref{alg:RCD_resi_multirc} fails to recover the true root-cause set. 
We therefore introduce a second non-cancellation assumption to rule out such premature screening.

\begin{assumption}\label{ass:nonRC-linear}
For each non-root cause $j\notin R$ with $\An(j)\cap R\neq\emptyset$ and every set $C\subseteq[p]\setminus\{j\}$ satisfying $C\cap\De(k)=\emptyset$ for some $k\in\An(j)\cap R$, we have $M_{j\mid C}\neq0$, where $M_{j\mid C}=(\mu_{X^I})_j-\beta_{j\mid C}^{\top}(\mu_{X^I})_C$ for nonempty $C$, and $M_{j\mid\emptyset}=(\mu_{X^I})_j$.
\end{assumption}

Assumption~\ref{ass:nonRC-linear} requires variables that are not root causes but have root-cause ancestors to be marginally aberrant and to retain nonzero residual means whenever the conditioning set excludes at least one such ancestor and all of its descendants. 
This assumption is mild in the sense that, as shown in Proposition~\ref{prop:measure-zero}, it fails only on a set of Lebesgue measure zero within each fixed graph and intervention-support parameter space. Together with Assumption~\ref{ass:RCalwaysAberrant-linear}, it guarantees the existence of a terminal search path whose candidate root-cause set is exactly $R$. The breadth-first search therefore returns exactly $R$, as stated in Theorem~\ref{thm:validity-multiRCD-linear}.


\begin{theorem}\label{thm:validity-multiRCD-linear}
    Under Assumptions~\ref{ass:RCalwaysAberrant-linear} and~\ref{ass:nonRC-linear}, Algorithm~\ref{alg:RCD_resi_multirc} returns the true root-cause set $R$ with $\mathcal{O}(p^{K+1})$ residual screenings.
\end{theorem}

Unlike exhaustive permutation search, which enumerates over $p!$ possibilities, this algorithm is computationally efficient, with $\mathcal{O}(p^{K+1})$ residual screenings when the root causes are identifiable.
In fact, a more refined bound is $\mathcal{O}(p+|A|^{K+1})$ where $A$ is the initial aberrant set (cf. Line~1 in Algorithm~\ref{alg:RCD_resi_multirc}).
The proof is deferred to Appendix~\ref{app:validity-multiRCD-linear}. 
Crucially, the proof relies on Proposition~\ref{prop:nonRC-linear1}, which characterizes the precise requirements on the conditioning set $C$ under which an aberrant non-root-cause returns back to normal, namely when the effects of its root-cause ancestors are properly accounted for.
These requirements are exactly those enforced along the execution of Algorithm~\ref{alg:RCD_resi_multirc}, allowing the algorithm to separate non-root-causes from the root causes. 
Specifically, Proposition~\ref{prop:nonRC-linear1} establishes the equivalence of the relevant conditional observational and interventional distributions. We further invoke Lemma~\ref{lem:ancestral-block-regression} to translate this distributional equivalence into the regression residual criterion $M_{j\mid C}=0$.

Theorem~\ref{thm:validity-multiRCD-linear} is stated under Assumptions~\ref{ass:RCalwaysAberrant-linear}-\ref{ass:nonRC-linear}. These assumptions are generally mild. In particular, for any fixed DAG and nonempty root cause set, these assumptions fail only on a Lebesgue-null subset of the corresponding parameter space. Consequently, they hold with probability one whenever the parameters are drawn from a distribution absolutely continuous with respect to Lebesgue measure on that space.
\begin{proposition}\label{prop:measure-zero}
    For a fixed DAG $G$ and root-cause set $R$, in the model parameter space, the set on which either Assumption~\ref{ass:RCalwaysAberrant-linear} or Assumption~\ref{ass:nonRC-linear} fails has Lebesgue measure zero.
\end{proposition}

Assumptions~\ref{ass:RCalwaysAberrant-linear}-\ref{ass:nonRC-linear} and Proposition~\ref{prop:measure-zero} are similar in spirit to the classical faithfulness assumption \citep{meek1995strong,spirtes2000causation,robins2003uniform,zhang2008detection,uhler2013geometry} studied for identifiability in structure learning, as they both impose a form of non-cancellation/nonzero-quantities. However, they are fundamentally different in the corresponding problems to solve. 
In the (Gaussian) linear setting, Faithfulness solely depends on the covariance structure, through the coefficient matrix $B$ and noise variances $D$. 
By contrast, RCD (Assumptions~\ref{ass:RCalwaysAberrant-linear}-\ref{ass:nonRC-linear} and Proposition~\ref{prop:measure-zero}) depends additionally on the intervention vector $\delta$ and its support.
Consequently, one assumption holding does not imply that the other holds.
See Appendix~\ref{app:proof:prop:measure-zero} for the proof.


\subsection{Further reducing computation via greedy pre-screening}\label{sec:mrca:algogreedy}

One may wonder whether Algorithm~\ref{alg:RCD_resi_multirc} can be simplified by proceeding greedily, adding a variable to the candidate root-cause set if including it as a predictor makes the largest number of remaining variables non-aberrant. This would avoid exploring multiple search branches and could substantially reduce computation.

However, a variable that explains the aberrancy of many other variables is not necessarily a root cause. The example in Figure~\ref{fig:demo} illustrates how this can cause the greedy approach to fail. 
In this case, the initial sets are $N=\{1,3\}$ and $A=\{2,4,5,6,7,8\}$. 
Since $X_6$ is the only parent of $X_7$ and $X_8$, regressing these two variables on the variables indexed by $N\cup\{6\}$ removes their intervention effects and gives zero residual means. Thus, adding $X_6$ explains the aberrancy of at least two variables, although $X_6$ is not a root cause. In contrast, adding the true root cause $X_2$ explains only the aberrancy of $X_4$, while adding $X_5$ explains none of the remaining variables. 
Therefore, the greedy rule must add a variable that is not a root cause at its first step and cannot return exactly $R$.


Although this greedy approach does not guarantee exact recovery, it can still be used to speed up Algorithm~\ref{alg:RCD_resi_multirc}. The key observation is that no true root cause can be screened out under Assumption~\ref{ass:RCalwaysAberrant-linear}. Thus, the candidate set returned by the greedy procedure, denoted by $R_{\mathrm{greedy}}$, satisfies $R\subseteq R_{\mathrm{greedy}}\subseteq A$. This suggests using greedy screening as a preliminary step to restrict candidate additions to $R_{\mathrm{greedy}}$ in Algorithm~\ref{alg:RCD_resi_multirc}.

Specifically, after obtaining $R_{\mathrm{greedy}}$, we apply Algorithm~\ref{alg:RCD_resi_multirc} with the search restricted to root cause candidates in this set. All variables are still used for regression and residual screening. This can reduce the number of search branches while retaining every true root cause as a candidate. The complete procedure is presented in Algorithm~\ref{alg:RCD-greedy-prescreen} in Appendix~\ref{app:greedy-prescreen-algo}. Proposition~\ref{prop:greedy-prescreen} shows that the algorithm is valid and gives a bound on its computational complexity.

\begin{proposition}\label{prop:greedy-prescreen}
Under Assumptions~\ref{ass:RCalwaysAberrant-linear} and~\ref{ass:nonRC-linear}, Algorithm~\ref{alg:RCD-greedy-prescreen} returns the true root-cause set $R$ with \\ $\mathcal O\!\left(p+|R_{\mathrm{greedy}}|\,|A|^2+|A|\,|R_{\mathrm{greedy}}|^K\right)$ residual screenings. 
\end{proposition}

In Proposition~\ref{prop:greedy-prescreen}, the term $|R_{\mathrm{greedy}}|\,|A|^2$ accounts for the greedy pre-screening stage, while $|A|\,|R_{\mathrm{greedy}}|^K$ bounds the subsequent restricted search. Compared with the bound $\mathcal O(p+|A|^{K+1})$ for Algorithm~\ref{alg:RCD_resi_multirc} in Theorem~\ref{thm:validity-multiRCD-linear}, this bound can be substantially smaller when $K\geq2$ and $|R_{\mathrm{greedy}}|$ is much smaller than $|A|$. The worst-case bound remains $\mathcal O(p^{K+1})$ for both algorithms.



\section{Sample version of the multiple RCD algorithm} \label{sec:mrca:sample}

\subsection{Standardized linear residual statistic and the plug-in algorithm}

Based on the population version Algorithm~\ref{alg:RCD_resi_multirc}, we now propose a sample version algorithm for observational samples $\bx_1,\dots,\bx_n$ and a single interventional sample $\bx^I$.
Since Algorithm~\ref{alg:RCD_resi_multirc} determines the aberrant sets $A$ and $A_{\cur}$ by checking whether the marginal mean differences and residual means are equal to zero, we need to replace these exact zero checks by thresholding suitable sample analogues.

In this paper, to determine the initial aberrant set $A$, we use the absolute $z$-score
\begin{align} \label{def:absolute_z_score}
\frac{|(\bx^I)_i-(\whmu_X)_i|}{\sqrt{\whSigma_{ii}}},
\end{align}
where $\whmu_X$ and $\whSigma$ are the estimated mean vector and covariance matrix obtained from the observational samples, and include variable $i$ in $A$ if its absolute $z$-score exceeds a given threshold $\omega$.

To obtain the updated aberrant set $A_{\cur}$ for given candidate set $D$ and conditioning set $C$, a natural idea might be to use the raw sample residual
\begin{align*}
    \widehat r_{D\mid C}
=(\bx^I)_{D} - \whalpha_{D\mid C} - \whbeta_{D\mid C}^{\top}(\bx^I)_{C},
\end{align*}
where $\widehat\beta_{D\mid C}$ and $\widehat\alpha_{D\mid C}$ are the plug-in regression coefficient matrix and intercept vector obtained from the observational samples. 
However, this raw residual is not directly suitable for thresholding to obtain $A_{\cur}$ for two reasons. First, residuals corresponding to different response variables generally have different variances, so their magnitudes are not directly comparable. More importantly, a large intervention strength $|\rho|$ may lead to aberrant values of $(\bx^I)_{C}$, which in turn amplify the effect of the estimation error in $\whbeta_{D\mid C}$ through the term $\whbeta_{D\mid C}^{\top}(\bx^I)_{C}$.
Formally, for a conditioning set $C$ and a variable $i$ whose population residual $r_{i\mid C} = (\mu_{X^{I}})_{i} - \alpha_{i\mid C} - \beta_{i\mid C}^{\top}(\mu_{X^{I}})_{C}=0$,
the raw sample residual $\widehat r_{i\mid C} = O_p\left(1+\frac{|\rho|}{\sqrt n}\right)$, which is undesirable because even a population-zero residual may become large when the intervention strength is large relative to the observational sample size.

To address these two issues, we propose the following absolute standardized residual statistic
\begin{align} \label{def:standarized_res}
    \whM_{i\mid C} = \frac{|\whr_{i\mid C}|}{\whnu_i} \quad \text{with} \quad
\widehat\nu_i^2 =\widehat\sigma^2_{i\mid C}
      \left( 1+\frac1n+ \frac{ \{(x^I)_{C}-(\widehat\mu_X)_{C}\}^{\top} \widehat\Sigma_{CC}^{-1} \{(x^I)_{C}-(\widehat\mu_X)_{C}\}} {n}\right),
\end{align}
where $ \whsigma^2_{i\mid C}=\whSigma_{ii} - \whSigma_{iC}\whSigma_{CC}^{-1}\whSigma_{Ci}$.
Compared with the raw sample residual, the standardized residual statistic has the desirable property that $\whM_{i\mid C} = O_p(1)$  whenever the corresponding population residual mean is zero.
In the remainder of the paper, we let $\whM_{j\mid\emptyset}$ denote the marginal absolute $z$-score in~\eqref{def:absolute_z_score} for simplicity. 
Formally, we have the following proposition describing the asymptotic performance of this statistic.
\begin{proposition}
\label{prop:standardized-residual-rate}
Suppose $\E[|\err_j|^4]<\infty$ for every $j\in[p]$. For any $i\in[p]$ and $C\subseteq[p]\setminus\{i\}$, the following hold as $n\to\infty$ and $|\rho|\to\infty$:
\begin{itemize}
    \item When $r_{i\mid C} = 0$, $\whM_{i\mid C}=O_p(1)$.
    \item When $r_{i\mid C} \neq 0$, $\frac{\widehat M_{i\mid C}}{b_{n,\rho}}\ge c+o_p(1)$ for some constant $c>0$, where $b_{n,\rho}=\frac{|\rho|}{\sqrt{1+\rho^2/n}}$.
\end{itemize} 
\end{proposition}

The $O_p(1)$ bound for $\widehat M_{i\mid C}$ when $r_{i\mid C}=0$ is due to the fact that only one interventional sample is available. Even if the regression parameters were known exactly, the residual would still contain randomness from the single interventional sample, so the standardized residual need not converge to zero.
Nevertheless, this $O_p(1)$ behavior is sufficient for consistent thresholding with a suitable threshold, since the standardized residual diverges for variables with $r_{i\mid C}\neq0$.

As an immediate consequence, the standardized residual statistic consistently distinguishes zero and nonzero population residual means by thresholding, provided the threshold sequence grows more slowly than $b_{n,\rho}$. 
\begin{corollary}\label{cor:standardized-residual-threshold}
Suppose $\E[|\err_j|^4]<\infty$ for every $j\in[p]$. Let $\omega_{n,\rho}$ be a threshold sequence satisfying
$
\omega_{n,\rho}\to\infty
\quad \text{and} \quad
\frac{\omega_{n,\rho}}{b_{n,\rho}}\to0.
$
Then
\[
\bbP\!\left(
\widehat M_{i\mid C}>\omega_{n,\rho}
\text{ if and only if }
r_{i\mid C}\neq0,\;
\forall\,i\in[p],\ C\subseteq[p]\setminus\{i\}
\right)\to1
\]
as $n\to\infty$ and $|\rho|\to\infty$.
\end{corollary}

A direct plug-in sample version of Algorithm~\ref{alg:RCD_resi_multirc} can then be obtained by using $\whM_{i\mid C}$ to determine the aberrant sets $A$ and $A_{\cur}$, respectively. The corresponding procedure is given in Algorithm~\ref{alg:RCD_resi_multirc_sample} and its consistency is shown in Theorem~\ref{thm:plug_in_algo_consistent}.
\begin{theorem}\label{thm:plug_in_algo_consistent}
Suppose Assumptions~\ref{ass:RCalwaysAberrant-linear} and~\ref{ass:nonRC-linear} hold and $\E[|\err_j|^4]<\infty$ for every $j\in[p]$. Let $\omega_{n,\rho}$ be a threshold sequence satisfying the conditions of Corollary~\ref{cor:standardized-residual-threshold}. Let $\widehat R$ be the output of Algorithm~\ref{alg:RCD_resi_multirc_sample} using the threshold $\omega_{n,\rho}$, and let $R$ denote the true root-cause set. Then, as $n\to\infty$ and $|\rho|\to\infty$,
\[
\bbP(\widehat R=R)\to1.
\]
\end{theorem}

\begin{algorithm}[htbp!]
\caption{Multiple linear RCD via iterative regression and residual screening (plug-in version)}
\label{alg:RCD_resi_multirc_sample}
\scriptsize
\begin{algorithmic}[1]
\Require Observational samples $x_1,\ldots,x_n\in\mathbb R^p$, one interventional sample $x^I\in\mathbb R^p$, threshold $\omega>0$
\Ensure Estimated root-cause set $\whR$
\State Obtain $\whmu_X$ and $\whSigma$ from the observational samples. Let $\widehat A=\{i\in[p]:|(\bx^I)_{i}-(\whmu_X)_{i}|/\sqrt{\whSigma_{ii}}>\omega\}$ and $\widehat N=[p]\setminus\widehat A$.
\If{$\widehat A=\emptyset$}
\State \Return $\emptyset$
\ElsIf{$|\widehat A|=1$}
\State \Return $\widehat A$
\EndIf
\State Initialize $\widehat{\mathcal F}_1\gets\emptyset$.
\For{$k\in\widehat A$}
\State $\widehat R_{\rm new}\gets\{k\}$, $\widehat C_{\rm new}\gets\widehat N\cup\{k\}$, $\widehat D_{\rm new}\gets\widehat A\setminus\{k\}$.
\State $\widehat{\mathcal F}_1\gets\widehat{\mathcal F}_1\cup\{(\widehat R_{\rm new},\widehat C_{\rm new},\widehat D_{\rm new})\}$.
\EndFor
\For{$\ell=1$ to $|\widehat A|-1$}
\State Initialize $\widehat{\mathcal F}_{\ell+1}\gets\emptyset$.
\For{$(\widehat R_{\rm cur},\widehat C_{\rm cur},\widehat D_{\rm cur})\in\widehat{\mathcal F}_{\ell}$}
\If{$\widehat D_{\rm cur}=\emptyset$}
\State \Return $\widehat R_{\rm cur}$
\EndIf
\State Compute $\whM_{\widehat D_{\rm cur}\mid\widehat C_{\rm cur}}$ according to \eqref{def:standarized_res}.
\State Define $\widehat A_{\rm cur}=\{(\widehat D_{\rm cur})_t:t\in[|\widehat D_{\rm cur}|],(\whM_{\widehat D_{\rm cur}\mid\widehat C_{\rm cur}})_t>\omega\}$ and $\widehat N_{\rm cur}=\widehat D_{\rm cur}\setminus\widehat A_{\rm cur}$.
\If{$\widehat A_{\rm cur}=\emptyset$}
\State \Return $\widehat R_{\rm cur}$
\EndIf
\For{$k\in\widehat A_{\rm cur}$}
\State $\widehat R_{\rm new}\gets\widehat R_{\rm cur}\cup\{k\}$, $\widehat C_{\rm new}\gets\widehat C_{\rm cur}\cup\widehat N_{\rm cur}\cup\{k\}$, $\widehat D_{\rm new}\gets\widehat A_{\rm cur}\setminus\{k\}$.
\State $\widehat{\mathcal F}_{\ell+1}\gets\widehat{\mathcal F}_{\ell+1}\cup\{(\widehat R_{\rm new},\widehat C_{\rm new},\widehat D_{\rm new})\}$.
\EndFor
\EndFor
\EndFor
\State \Return $\widehat A$
\end{algorithmic}
\end{algorithm}

\subsection{Path-based root cause scoring algorithm} \label{sec:scorealgorithm}
The plug-in Algorithm~\ref{alg:RCD_resi_multirc_sample}, however, returns only an estimated root-cause set, which does not reflect the relative strength of evidence that each variable is a root cause. 
In addition, the returned set depends on the search order, since another set of the same size may also satisfy the termination condition. 
Furthermore, the performance of the algorithm depends heavily on the choice of a single threshold, which can be difficult to select in practice. 
For these reasons, we propose a path-based scoring algorithm that uses information obtained along the search paths to assign a continuous score to each variable, with larger scores indicating stronger evidence that the variable is a root cause.

Recall that the population Algorithm~\ref{alg:RCD_resi_multirc} makes a sequence of exact zero-versus-nonzero decisions. 
Along a correct path, each screening step separates the variables that remain aberrant from those whose residual means have become zero. In the sample version, however, these decisions are subject to estimation error. A natural way to quantify the evidence supporting a path is therefore to examine whether, at every step, there is a large empirical gap between the variables classified as aberrant and those classified as normal. We follow this idea and define the corresponding scores below.

As discussed in Section~\ref{sec:mrca:algo}, when Algorithm~\ref{alg:RCD_resi_multirc_sample} terminates at step $\ell=\whK\geq1$, its sequence of screening decisions corresponds to a path
\begin{align}\label{eq:path_sample}
    P(\omega)=(N_0,r_1,N_1,r_2,N_2,\ldots,r_{\whK},N_{\whK}),
\end{align}
where $\omega$ is the threshold used to determine the normal and aberrant sets, and $N_0=\widehat N$ is the initial normal set obtained in line~1 of Algorithm~\ref{alg:RCD_resi_multirc_sample}. 
At each step $t=1,\dots,\whK$ along this path, $r_t$ is added to the provisional root-cause set. The algorithm then determines whether the aberrancy of the remaining variables
\begin{equation*}
    D_t
    =
    N_t\cup\{r_{t+1}\}\cup N_{t+1}\cup\cdots
    \cup\{r_{\whK}\}\cup N_{\whK}
\end{equation*}
can be explained by conditioning on
\begin{equation*}
    C_t=C_{t-1}\cup N_{t-1}\cup\{r_t\},
    \quad \text{with } C_0=\emptyset.
\end{equation*}
This step partitions $D_t$ into the normal set $N_t$ and the aberrant set $A_t=D_t\setminus N_t$. 

To assess the evidence supporting the choice of $r_t$ as a candidate root cause, we compare the residual statistics of the variables that remain aberrant, together with that of $r_t$, with those of the variables classified as normal. We consider two ways of quantifying this separation. 
The relative-separation score directly compares the smallest residual statistic on the candidate-and-aberrant side with the largest residual statistic on the normal side. The threshold-based score measures the separation through the threshold $\omega$, using the smaller of the margins on its two sides.

Specifically, for $j\in[p]$ and $C\subseteq[p]\setminus\{j\}$, let $\whM_{j\mid C}$ denote the standardized linear residual statistic defined in~\eqref{def:standarized_res}. 
With $[x]_+=\max\{0,x\}$, we define the nonnegative scores
\begin{align}
G^{\mathrm{relative}}_t(P;\omega)
&=
\left[
\frac{
\left(\min_{j\in A_t}\whM_{j\mid C_t}
\wedge \whM_{r_t\mid C_t\setminus\{r_t\}}\right)
-\max_{j\in N_t}\whM_{j\mid C_t}
}{
\max_{j\in N_t}\whM_{j\mid C_t}\vee1
}
\right]_+
\label{def:G1}
\\
\text{and}\quad
G^{\mathrm{threshold}}_t(P;\omega)
&=
\left[
\min\left\{
\frac{
\min_{j\in A_t}\whM_{j\mid C_t}
\wedge \whM_{r_t\mid C_t\setminus\{r_t\}}
}{\omega}-1,
\;
\frac{\omega}{
\max_{j\in N_t}\whM_{j\mid C_t}\vee1
}-1
\right\}
\right]_+.
\label{def:G2}
\end{align}
In both scores, taking the maximum with $1$ prevents the score from becoming excessively large merely because the normal-side residual statistics are accidentally very small.
The inclusion of $\whM_{r_t\mid C_t\setminus\{r_t\}}$ allows the final candidate root cause to be scored when $A_t=\emptyset$, with the convention $\min_{j\in A_t}\whM_{j\mid C_t}=\infty$.
When $N_t=\emptyset$, there is no normal-side residual statistic against which to measure separation. We therefore compare the residual statistics of the candidate and the remaining aberrant variables directly with the threshold $\omega$ and define $G^{\mathrm{relative}}_t(P;\omega)=G^{\mathrm{threshold}}_t(P;\omega)=\left[\bigl(\min_{j\in A_t}\whM_{j\mid C_t}\wedge\whM_{r_t\mid C_t\setminus\{r_t\}}\bigr)/\omega-1\right]_+$. 


Given the scores $G_1(P;\omega),\ldots,G_{\whK}(P;\omega)$ of the candidate root causes along a path $P$, we define the path score as
\begin{equation}\label{eq:path-score}
    G(P;\omega)=\min\{G_1(P;\omega),\ldots,G_{\whK}(P;\omega)\}.
\end{equation}
Thus, a path receives a high score only when every candidate root cause along the path receives a high score. 

As discussed earlier in this subsection, there may be multiple terminal paths of the same shortest length. Let $\mP_{\whK}(\omega)$ denote the set of terminal paths of length $\whK$, where $\whK$ is the shortest terminal-path length obtained from the sample under threshold $\omega$. We define the threshold-specific score of variable $i$ as
\begin{equation*}
\whS_i(\omega)=\max_{P\in\mP_{\whK}(\omega):\,i\in R(P;\omega)}G(P;\omega),
\end{equation*}
where $R(P;\omega)=\{r_1,\ldots,r_{\whK}\}$ is the candidate root-cause set associated with path $P$, and the maximum is defined as zero if no such path contains $i$.
Finally, the score of variable $i$ is obtained by maximizing its threshold-specific score over a collection of thresholds $\Omega$:
\begin{equation}\label{eq:finalscore}
    \whS_i=\max_{\omega\in\Omega}\whS_i(\omega).
\end{equation}
Thus, a variable receives a high score if, for at least one threshold $\omega$, it appears as a candidate root cause in a shortest terminal path whose screening decisions are well separated at every step.

Because candidate root causes on the same terminal path receive the same path score, ties may remain. For each variable, we retain its largest local score among the paths attaining its final score. 
Variables with equal positive final scores are then ranked in decreasing order of their retained local scores, with any remaining ties broken randomly.
We implement this ordering through small positive adjustments that preserve the ordering of unequal final scores. 
Variables with zero path-based scores, including those that do not appear in any shortest terminal path under any threshold, receive fallback scores based on their marginal absolute $z$-scores. 
These fallback scores preserve the ordering of such variables by their marginal absolute $z$-scores while remaining below all positive path-based scores. See Algorithm~\ref{alg:fallback_score} in Appendix~\ref{app:fallback-scoring} for details. 

The complete path-based root cause scoring procedure is summarized in Algorithm~\ref{alg:RCD_resi_multirc_score}. If an upper bound $K_{\max}\ge K$ on the number of root causes is available, we can use it to reduce computation by restricting the search depth to $\min\{K_{\max},|\widehat A_0|\}$ for each threshold. Theorem~\ref{thm:score_algo_consistent} shows that, with probability tending to one, every root cause receives a higher score than every non-root cause.


\begin{theorem}
\label{thm:score_algo_consistent}
Suppose Assumptions~\ref{ass:RCalwaysAberrant-linear} and~\ref{ass:nonRC-linear} hold and $\E[|\err_j|^4]<\infty$ for every $j\in[p]$. Let $\Omega_{n,\rho}$ be a nonempty finite set of positive thresholds satisfying
$
\min_{\omega\in\Omega_{n,\rho}}\omega\to\infty
\quad\text{and}\quad
\frac{\max_{\omega\in\Omega_{n,\rho}}\omega}{b_{n,\rho}}\to0.
$
Let $\whS^{\rm rc}_1,\ldots,\whS^{\rm rc}_p$ be the scores returned by Algorithm~\ref{alg:RCD_resi_multirc_score} using $\Omega_{n,\rho}$. Then, as $n,|\rho|\to\infty$,
\[
\bbP\left(
\min_{i\in R}\whS^{\rm rc}_i
>
\max_{i\notin R}\whS^{\rm rc}_i
\right)\to1.
\]
When $R=[p]$, we use the convention $\max_{i\notin R}\whS^{\rm rc}_i=-\infty$.
\end{theorem}


\begin{algorithm}[htbp!]
\caption{Multiple linear RCD via iterative regression and residual screening (scoring version)}
\label{alg:RCD_resi_multirc_score}
\scriptsize
\begin{algorithmic}[1]
\Input Observational samples $\bx_1,\ldots,\bx_n\in\bbR^p$, one interventional sample $\bx^I\in\bbR^p$, 
positive thresholds $\Omega=\{\omega_1,\ldots,\omega_L\}$, and a local score $G_t$ chosen as either~\eqref{def:G1} or~\eqref{def:G2}.
\Output Root-cause scores $\whS^{rc}_1,\ldots,\whS^{rc}_p$.

\State Estimate $\whmu_X$ and $\whSigma$ from the observational samples.
\State Set $\whZ_i=|(\bx^I)_i-(\whmu_X)_i|/\sqrt{\whSigma_{ii}}$ and initialize $\whS_i\gets0$, $\widehat L_i\gets0$ for all $i\in[p]$.

\For{$\omega\in\Omega$}
    \State $\widehat A_0\gets\{i\in[p]:\whZ_i>\omega\}$, $\widehat N_0\gets[p]\setminus\widehat A_0$.
    \If{$\widehat A_0=\emptyset$}
        \State Continue with the next $\omega$.
    \EndIf

    \State $\widehat{\mathcal F}_1\gets\{((k),\widehat N_0\cup\{k\},\widehat A_0\setminus\{k\},()):k\in\widehat A_0\}$.

    \For{$\ell=1,\ldots,|\widehat A_0|$}
        \State $\widehat{\mathcal F}_{\ell+1}\gets\emptyset$, $\mathrm{Terminal}\gets\mathrm{False}$.
        \For{$(\widehat R_{\rm cur},\widehat C_{\rm cur},\widehat D_{\rm cur},\widehat G_{\rm cur})\in\widehat{\mathcal F}_{\ell}$}
            \State Write $\widehat R_{\rm cur}=(r_1,\ldots,r_\ell)$.
            \If{$\widehat D_{\rm cur}=\emptyset$}
                \State $\widehat A_{\rm cur}\gets\emptyset$, $\widehat N_{\rm cur}\gets\emptyset$.
            \Else
                \State Compute $\whM_{\widehat D_{\rm cur}\mid\widehat C_{\rm cur}}$ according to~\eqref{def:standarized_res}.
                \State $\widehat A_{\rm cur}\gets\{i\in\widehat D_{\rm cur}:\whM_{i\mid\widehat C_{\rm cur}}>\omega\}$, $\widehat N_{\rm cur}\gets\widehat D_{\rm cur}\setminus\widehat A_{\rm cur}$.
            \EndIf

            \State Compute local score $\whG$ with $(r_t=r_\ell,C_t=\widehat C_{\rm cur},N_t=\widehat N_{\rm cur},A_t=\widehat A_{\rm cur})$.
            \State $\widehat G_{\rm new}\gets(\widehat G_{\rm cur},\whG)$.

            \If{$\widehat A_{\rm cur}=\emptyset$}
                \State $\widehat g_{\rm path}\gets\min_{t\in[\ell]}(\widehat G_{\rm new})_t$.
                \For{$t\in[\ell]$}
                    \If{$\widehat g_{\rm path}>\whS_{r_t}$}
                        \State $\whS_{r_t}\gets\widehat g_{\rm path}$, $\widehat L_{r_t}\gets(\widehat G_{\rm new})_t$.
                    \ElsIf{$\widehat g_{\rm path}=\whS_{r_t}$}
                        \State $\widehat L_{r_t}\gets\max\{\widehat L_{r_t},(\widehat G_{\rm new})_t\}$.
                    \EndIf
                \EndFor
                \State $\mathrm{Terminal}\gets\mathrm{True}$.
            \Else
                \For{$k\in\widehat A_{\rm cur}$}
                    \State $\widehat{\mathcal F}_{\ell+1}\gets\widehat{\mathcal F}_{\ell+1}\cup\{((\widehat R_{\rm cur},k),\widehat C_{\rm cur}\cup\widehat N_{\rm cur}\cup\{k\},\widehat A_{\rm cur}\setminus\{k\},\widehat G_{\rm new})\}$.
                \EndFor
            \EndIf
        \EndFor
        \If{$\mathrm{Terminal}$}
            \State Continue with the next $\omega$. \Comment{All terminal paths at this level have been scored.}
        \EndIf
    \EndFor
\EndFor

\State Break ties among equal positive $\whS_i$ by decreasing $\widehat L_i$, with remaining ties broken randomly, using small positive adjustments that preserve the ordering of unequal scores.
\State Apply Algorithm~\ref{alg:fallback_score} to $\widehat S=(\whS_1,\ldots,\whS_p)$ and $\widehat Z=(\whZ_1,\ldots,\whZ_p)$ to assign fallback scores to variables with zero scores and obtain the final scores $\widehat S^{rc}$.
\State \Return $\whS^{rc}_1,\ldots,\whS^{rc}_p$.
\end{algorithmic}
\end{algorithm}




\subsection{A fast root cause discovery algorithm via pre-screening}

Similarly to the population procedure in Section~\ref{sec:mrca:algogreedy}, we can reduce computation through greedy pre-screening. For each threshold $\omega$, we first construct a candidate set $\widehat R_{\mathrm{greedy}}(\omega)$. We then apply Algorithm~\ref{alg:RCD_resi_multirc_score}, allowing only variables in this set to be added to the candidate root-cause set. All variables remain available for regression and residual screening. This can substantially reduce the number of search paths when the greedy candidate set is small. The procedure is summarized in Algorithm~\ref{alg:RCD-greedy-prescreen-score} in Appendix~\ref{app:greedy-prescreen-algo_score}.

Theorem~\ref{thm:score-prescreen-consistent} below shows the validity of this algorithm.
\begin{theorem}
\label{thm:score-prescreen-consistent}
Under the assumptions and threshold conditions of Theorem~\ref{thm:score_algo_consistent}, let $\whS^{\rm rc}_1,\ldots,\whS^{\rm rc}_p$ be the scores returned by Algorithm~\ref{alg:RCD-greedy-prescreen-score} using $\Omega_{n,\rho}$. Then, as $n,|\rho|\to\infty$,
\[
\bbP\left(
\min_{i\in R}\whS^{\rm rc}_i
>
\max_{i\notin R}\whS^{\rm rc}_i
\right)\to1.
\]
When $R=[p]$, we use the convention $\max_{i\notin R}\whS^{\rm rc}_i=-\infty$.
\end{theorem}

\section{A generic RCD framework and extension to nonparametric settings}\label{sec:nonparam}

The key idea of Algorithm~\ref{alg:RCD_resi_multirc} is more general: it is not restricted to linear SEMs or to residual-based measures of aberrancy.
Indeed, a key advantage of the regression perspective introduced in Section~\ref{sec:reg} is that it sheds light on how nonparametric RCD can be achieved, including the case of multiple root causes. 
Moreover, when i.i.d. interventional samples are available, one can adopt powerful tools for detecting aberrancy beyond the mean-shift intervention in \eqref{eq:linearSEMobsint}. 
Motivated by this, we present a generic root cause discovery framework here.
Specifically, we directly work with the observational and interventional distributions. Suppose the observational data come from distribution (density function) $f(X)=\prod_{j=1}^p f(X_j\given X_{\Pa(j)})$, and the intervention distribution factorizes as
\begin{align}\label{eq:nonparametric-modularity}
    f^I(X) = \prod_{r\in R}f^I(X_r\given X_{\Pa(r)})\prod_{j\notin R} f(X_j\given X_{\Pa(j)}) \,.
\end{align}
This factorization means the intervention only affects the conditional distribution of the root causes. For each $r\in R$, the conditional $f^I(X_r\given X_{\Pa(r)})$ is different from the observational counterpart $f(X_r\given X_{\Pa(r)})$. By ``different'', we mean they  are not the same as functions of $(x_{j}, x_{\Pa(j)})$.
Importantly, the Markov property with respect to DAG $G$ continues to hold in the intervention distribution.
Linear SEM~\eqref{eq:linearSEMobsint} is a special case with $f^I(X_r\given X_{\Pa(r)})$ being the mean-shifted version of $f(X_r\given X_{\Pa(r)})$.

We present the generic framework in Algorithm~\ref{alg:multi-root-search-generic}, which operates directly on data distributions for simplicity, and defer the detailed assumptions and the sample-version algorithm to Appendix~\ref{app:nonparam}.
Algorithm~\ref{alg:multi-root-search-generic} generalizes Algorithm~\ref{alg:RCD_resi_multirc} by replacing the residual screening step (Lines~18--20) with a generic \textsc{Aberrant Test} (Algorithm~\ref{alg:abt}), which determines which currently aberrant nodes in $D_{\cur}$ become non-aberrant after conditioning on the variables in $C_{\cur}$, thereby partitioning $D_{\cur}$ into the sets $A_{\cur}$ and $N_{\cur}$. 
Such an \textsc{Aberrant Test} can be implemented using any suitable two-sample test or outlier-detection procedure. 
This extension hinges on Proposition~\ref{prop:nonRC-linear1}, which underlies the proof of Theorem~\ref{thm:validity-multiRCD-linear} and continues to hold in the nonparametric setting.
Since it essentially gives equality of the relevant conditional distributions before and after intervention once the root causes have been properly accounted for, this key property used to identify non-root causes carries over naturally beyond the linear model. 
The overall framework functions in exactly the same way while kept to be succinct, and correctly recovers the root causes under assumptions that resemble the ones in linear setting, see Theorem~\ref{thm:generic-oracle-recovery}.


\begin{algorithm}[htbp]
	\caption{A generic root cause discovery framework}
	\label{alg:multi-root-search-generic}
	\begin{algorithmic}[1]
		\Input Observational and interventional distributions, maximum number of root causes $K_{\max}$
		\Output Estimated root-cause set $\widehat{R}$
        \State $\mathcal F_0\gets\{(\emptyset,\emptyset,[p])\}$.
		\State $R \gets \emptyset,\; C \gets \emptyset,\; D \gets [p]$
		\For{$\ell = 0$ {\bf to} $K_{\max}$}
		\State $\mathcal{F}_{\ell+1} \gets \emptyset$
		\ForAll{$(R_{\cur}, C_{\cur}, D_{\cur}) \in \mathcal{F}_\ell$}
		\State $(A_{\cur}, N_{\cur}) \gets \textsc{Aberrant test}(C_{\cur}, D_{\cur})$
		\If{$A_{\cur} = \emptyset$}
		\State \Return $R_{\cur}$ \Comment{All abnormality explained}
		\EndIf
        \If{$\ell<K_{\max}$}
            \ForAll{$k\in A_{\cur}$}
                \State $R_{\mathrm{new}}\gets R_{\cur}\cup\{k\}$.
                \State $C_{\mathrm{new}}\gets C_{\cur}\cup N_{\cur}\cup\{k\}$.
                \State $D_{\mathrm{new}}\gets A_{\cur}\setminus\{k\}$.
                \State $\mathcal F_{\ell+1}\gets\mathcal F_{\ell+1}\cup\{(R_{\mathrm{new}},C_{\mathrm{new}},D_{\mathrm{new}})\}$.
            \EndFor
        \EndIf
		\EndFor
		\EndFor
		\State \Return $\emptyset$ \Comment{No solution found within $K_{\max}$ iterations}
	\end{algorithmic}
\end{algorithm}


\section{Experiments}\label{sec:expt}
We now evaluate the finite-sample performance of the proposed methods through simulation studies. All simulations are implemented in Python, and the code is available at \url{https://github.com/Jinzhou-Li/MultipleRCD}.

\subsection{Simulation setup and methods}\label{sec:expt:simu}



\paragraph{Data generation.}
We generate observational and interventional samples from the linear SEMs in~\eqref{eq:linearSEMobsint} with $p=20$ variables. Specifically, the entries of the intercept vector $b$ are independently sampled from $U(-10,10)$, and the noise vector $\err$ follows $\mathcal N(\mathbf{0}_p,D)$ with diagonal covariance matrix $D$. To construct $B$, we first generate a strictly lower-triangular matrix of initial edge weights, with each entry independently nonzero with probability $s$. Each nonzero weight has magnitude sampled from $U(2,6)$ and an independently assigned positive or negative sign with equal probability. To avoid a systematic increase in marginal variance along the causal ordering \citep{reisach2021beware, ng2024structure}, we independently sample target marginal variances $v_j\sim U(5,20)$ and rescale the edge weights and noise variances so that $\Var(X_j)=v_j$. Details of this construction are given in Appendix~\ref{app:simulation-rescaling}. 
We also randomly permute the variables and the corresponding SEM parameters so that the methods are not given the causal ordering.

For each setting, we generate $100$ independent SEMs. For each SEM, we simulate $n$ observational samples and $10$ interventional samples with independent noise realizations. To generate each interventional sample, we uniformly select $K$ distinct root causes and add a positive shift $\rho\sqrt{v_r}$ to the structural equation of each root cause $r$. Equivalently, in~\eqref{eq:linearSEMobsint}, we set $\delta_r=\sqrt{v_r}$ for $r\in R$ and $\delta_j=0$ otherwise. Thus, $\rho$ measures intervention strength in units of each target's observational marginal standard deviation. The root-cause set is sampled separately for each interventional sample. Each method analyzes one interventional sample at a time using the same observational dataset, giving $1000$ interventional cases per setting.

We use $(n,\rho,s,K)=(2500,50,0.5,3)$ as the baseline and consider the following settings:
\begin{itemize}
    \item Fix $(n,\rho,s)=(2500,50,0.5)$ and vary $K\in\{1,3,5\}$.
    \item Fix $(n,K,s)=(2500,3,0.5)$ and vary $\rho\in\{20,50,80\}$.
    \item Fix $(K,\rho,s)=(3,50,0.5)$ and vary $n\in\{500,2500,4500\}$.
    \item Fix $(n,K,\rho)=(2500,3,50)$ and vary $s\in\{0.2,0.5,0.8\}$.
\end{itemize}
These choices give nine distinct settings, with the baseline results repeated in the middle panel of each row of Figure~\ref{fig:cumrank}.

\paragraph{Implemented methods.}
We compare the following seven methods, none of which receives the causal graph or the true number of root causes:
\begin{itemize}
    \item \textbf{Z-score}: the absolute marginal $z$-score of each variable relative to the observational data.
    \item \textbf{Cholesky}: the permutation--Cholesky method of \citet{li2024root}, implemented based on the authors' code at \url{https://github.com/Jinzhou-Li/RootCauseDiscovery}. We use thresholds $\{0.1,0.3,\ldots,4.9\}$ on squared marginal $z$-scores and ten randomized orderings per candidate at each retained threshold.
    \item \textbf{SJ}: the method of \citet{schkoda2025root}, implemented based on the authors' code at \url{https://github.com/DanielaSchkoda/CyclicRCA}. We use an empirical-covariance precision estimate and their default anomaly-mask threshold of $0.1$.
    \item \textbf{Proposed (relative)} and \textbf{Proposed (threshold)}: Algorithm~\ref{alg:RCD_resi_multirc_score}, using the relative-separation score~\eqref{def:G1} and threshold-based score~\eqref{def:G2}, respectively.
    \item \textbf{Pre-screened (relative)} and \textbf{Pre-screened (threshold)}: Algorithm~\ref{alg:RCD-greedy-prescreen-score}, which applies greedy pre-screening before the scoring procedure, using the relative-separation and threshold-based scores, respectively.
\end{itemize}
All four proposed variants use $\Omega=\{2,2.5,3,3.5,4,4.5,5\}$ and set the maximum search depth to $K_{\max}=10$ to reduce computation.

\paragraph{Evaluation.}
For each interventional case, we rank all $p$ variables in decreasing order of their final scores, with rank $1$ indicating the highest score. Any remaining exact ties are broken uniformly at random. We evaluate ranking performance through the cumulative rank distribution of the true root causes. For each setting with $M=1000$ interventional cases, this is defined as
\[
\widehat F(t)=\frac{1}{MK}\sum_{a=1}^{M}\sum_{r\in R_a}\mathbf{1}\{\operatorname{rank}_a(r)\le t\},
\qquad t=1,\ldots,p,
\]
where $R_a$ is the true root-cause set in case $a$ and $\operatorname{rank}_a(r)$ is the rank assigned to variable $r$. Thus, $\widehat F(t)$ is the proportion of true root causes ranked among the top $t$ variables, and higher curves indicate better performance. In particular, $\widehat F(K)$ is the proportion of true root causes ranked among the top $K$ variables. The true number of root causes $K$ is used only for evaluation.



\subsection{Simulation results}\label{sec:expt:simu-results}

\begin{figure}[!htbp]
  \centering
  \includegraphics[width=\textwidth,height=0.78\textheight,keepaspectratio]{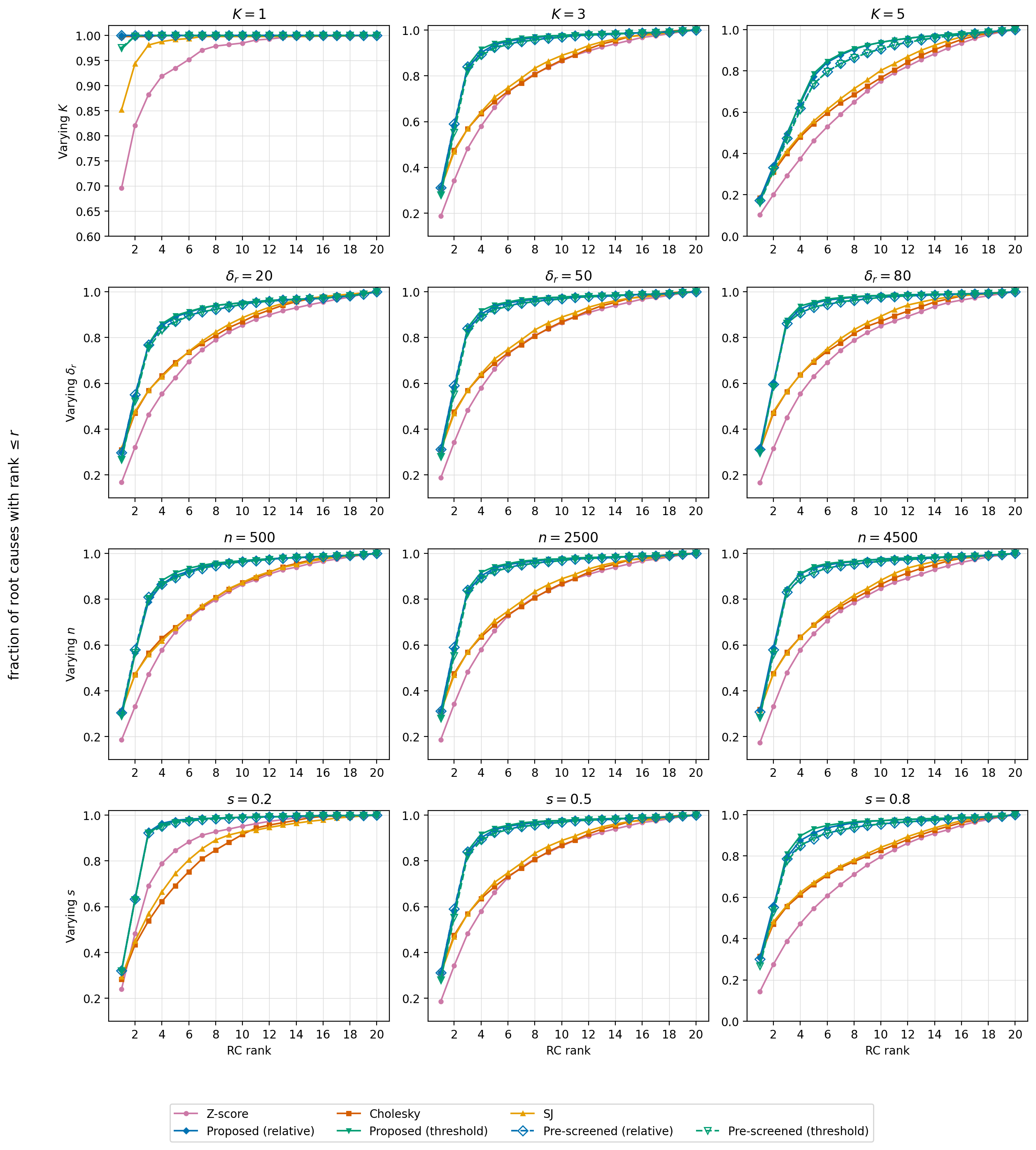}
  \caption[Cumulative root-cause rank distributions for $p=20$.]{Cumulative root-cause rank distributions for $p=20$, based on $100$ SEMs and ten interventional cases per SEM in each setting. From top to bottom, rows vary the number of root causes $K$, intervention strength $\rho$ (labeled $\delta_r$), observational sample size $n$, and edge probability $s$. The other parameters are fixed at their baseline values $(n,\rho,s,K)=(2500,50,0.5,3)$, and the middle panels repeat the baseline results.} 
  \label{fig:cumrank}
\end{figure}

Figure~\ref{fig:cumrank} shows that the proposed methods generally rank the true root causes higher than Z-score, Cholesky, and SJ in the multiple-root-cause settings. Their advantage is particularly apparent at small ranks, indicating that more true root causes appear near the top of the ranking. In the single-root-cause setting, Cholesky and both relative-score variants perform very well, while the threshold-score variants are slightly less accurate.
The pre-screened methods achieve ranking performance comparable to their corresponding original versions in most settings and occasionally perform better. However, the difference becomes more apparent when $K=5$, where both pre-screened variants perform worse than their original counterparts. Neither the relative-separation score nor the threshold-based score consistently outperforms the other across all settings.
Stronger interventions generally improve the performance of the proposed methods, whereas increasing the observational sample size has a more modest and less uniform effect. Ranking performance generally deteriorates as the number of root causes or graph density increases. Nevertheless, the proposed methods, including the pre-screened variants, retain a clear advantage over the competing methods in these more challenging settings.

We also compare computation times in Appendix~\ref{app:computation-time}. Greedy pre-screening substantially reduces computation in the multiple-root-cause settings, with particularly large savings when more root causes are present.

\section{Conclusion}\label{sec:concl}

We studied multiple root cause discovery from observational data and a single interventional sample, without requiring knowledge of the causal graph or the number of root causes. We showed that multiple root causes are not identifiable in general and proved identifiability under a non-cancellation assumption. Building on a regression perspective, we developed algorithms based on iterative regression and residual screening, with theoretical recovery guarantees and greedy pre-screening to further reduce computation.

For the sample setting, we proposed root-cause scores and proved ranking consistency under suitable assumptions as the observational sample size and intervention strength increase. Our simulations demonstrate favorable ranking performance and the computational benefits of greedy pre-screening. We also extended the framework to nonparametric SEMs through conditional-distribution comparisons, providing a basis for root cause discovery beyond linear models.

\paragraph{AI Usage Statement:} The authors used ChatGPT (OpenAI) and Claude (Anthropic) during manuscript preparation to assist with coding, proofs and drafting.
The authors reviewed and verified all resulting suggestions and take full responsibility for the content of the manuscript.

\bibliographystyle{abbrvnat}
\bibliography{Reference}

@article{evans2020model,
  author  = {Evans, Robin J.},
  title   = {Model selection and local geometry},
  journal = {The Annals of Statistics},
  year    = {2020},
  volume  = {48},
  number  = {6},
  pages   = {3513--3544},
  doi     = {10.1214/19-AOS1940}
}

@book{pearl2009causality,
  author    = {Pearl, Judea},
  title     = {Causality: Models, Reasoning, and Inference},
  edition   = {2},
  publisher = {Cambridge University Press},
  year      = {2009},
  doi       = {10.1017/CBO9780511803161}
}

@inproceedings{meek1995strong,
  author    = {Meek, Christopher},
  title     = {Strong Completeness and Faithfulness in {Bayesian} Networks},
  booktitle = {Proceedings of the Eleventh Conference on Uncertainty in Artificial Intelligence},
  pages     = {411--418},
  year      = {1995},
  publisher = {Morgan Kaufmann},
  url       = {https://arxiv.org/abs/1302.4973}
}

@article{chickering2002optimal,
  author  = {Chickering, David Maxwell},
  title   = {Optimal Structure Identification With Greedy Search},
  journal = {Journal of Machine Learning Research},
  volume  = {3},
  pages   = {507--554},
  year    = {2002}
}

@article{pourahmadi1999joint,
  author  = {Pourahmadi, Mohsen},
  title   = {Joint mean-covariance models with applications to longitudinal data: unconstrained parameterisation},
  journal = {Biometrika},
  volume  = {86},
  number  = {3},
  pages   = {677--690},
  year    = {1999},
  doi     = {10.1093/biomet/86.3.677}
}

@article{pourahmadi2011covariance,
  author  = {Pourahmadi, Mohsen},
  title   = {Covariance Estimation: The {GLM} and Regularization Perspectives},
  journal = {Statistical Science},
  volume  = {26},
  number  = {3},
  pages   = {369--387},
  year    = {2011},
  doi     = {10.1214/11-STS358}
}

@article{li2024root,
  title={Root cause discovery via permutations and {Cholesky} decomposition},
  author={Li, Jinzhou and Chu, Benjamin B. and Scheller, Ines F. and Gagneur, Julien and Maathuis, Marloes H.},
  journal={Journal of the Royal Statistical Society Series B: Statistical Methodology},
  volume={88},
  number={3},
  pages={779--798},
  year={2026},
  doi={10.1093/jrsssb/qkaf066},
  url={https://doi.org/10.1093/jrsssb/qkaf066}
}

@inproceedings{schkoda2025root,
  title={Root Cause Analysis of Outliers in Unknown Cyclic Graphs},
  author={Schkoda, Daniela and Janzing, Dominik},
  booktitle={Proceedings of the 29th International Conference on Artificial Intelligence and Statistics},
  volume={300},
  series={Proceedings of Machine Learning Research},
  pages={622--630},
  publisher={PMLR},
  year={2026},
  url={https://proceedings.mlr.press/v300/schkoda26a.html}
}

@article{mityagin2015zero,
  title={The zero set of a real analytic function},
  author={Mityagin, Boris},
  journal={arXiv preprint arXiv:1512.07276},
  year={2015}
}

@book{koller2009probabilistic,
  title={Probabilistic graphical models: principles and techniques},
  author={Koller, Daphne and Friedman, Nir},
  year={2009},
  publisher={MIT press}
}

@article{reisach2021beware,
	title={Beware of the simulated {DAG}! {C}ausal discovery benchmarks may be easy to game},
	author={Reisach, Alexander and Seiler, Christof and Weichwald, Sebastian},
	journal={Advances in Neural Information Processing Systems},
	volume={34},
	pages={27772--27784},
	year={2021}
}

@inproceedings{ng2024structure,
	title={Structure learning with continuous optimization: {A} sober look and beyond},
	author={Ng, Ignavier and Huang, Biwei and Zhang, Kun},
	booktitle={Causal Learning and Reasoning},
	pages={71--105},
	year={2024},
	organization={PMLR}
}

@inproceedings{budhathoki2022causal,
  title={Causal structure-based root cause analysis of outliers},
  author={Budhathoki, Kailash and Minorics, Lenon and Bl{\"o}baum, Patrick and Janzing, Dominik},
  booktitle={Proceedings of the 39th International Conference on Machine Learning},
  volume={162},
  series={Proceedings of Machine Learning Research},
  pages={2357--2369},
  publisher={PMLR},
  year={2022},
  url={https://proceedings.mlr.press/v162/budhathoki22a.html}
}

@inproceedings{ikram2022root,
  title={Root Cause Analysis of Failures in Microservices through Causal Discovery},
  author={Ikram, Azam and Chakraborty, Sarthak and Mitra, Subrata and Saini, Shiv Kumar and Bagchi, Saurabh and Kocaoglu, Murat},
  booktitle={Advances in Neural Information Processing Systems},
  volume={35},
  pages={31158--31170},
  year={2022},
  url={https://proceedings.neurips.cc/paper_files/paper/2022/hash/c9fcd02e6445c7dfbad6986abee53d0d-Abstract.html}
}

@inproceedings{ikram2025root,
  title={Root Cause Analysis of Failures from Partial Causal Structures},
  author={Ikram, Azam and Lee, Kenneth and Agarwal, Shubham and Saini, Shiv Kumar and Bagchi, Saurabh and Kocaoglu, Murat},
  booktitle={Proceedings of the Forty-first Conference on Uncertainty in Artificial Intelligence},
  volume={286},
  series={Proceedings of Machine Learning Research},
  pages={1794--1818},
  publisher={PMLR},
  year={2025},
  url={https://proceedings.mlr.press/v286/ikram25a.html}
}

@article{xin2023causalrca,
  title   = {{CausalRCA}: Causal inference based precise fine-grained root cause localization for microservice applications},
  author  = {Xin, Ruyue and Chen, Peng and Zhao, Zhiming},
  journal = {Journal of Systems and Software},
  volume  = {203},
  pages   = {111724},
  year    = {2023},
  doi     = {10.1016/j.jss.2023.111724},
  url     = {https://doi.org/10.1016/j.jss.2023.111724}
}

@inproceedings{rothenhaeusler2015backshift,
  title={{BACKSHIFT}: Learning causal cyclic graphs from unknown shift interventions},
  author={Rothenh{\"a}usler, Dominik and Heinze, Christina and Peters, Jonas and Meinshausen, Nicolai},
  booktitle={Advances in Neural Information Processing Systems},
  volume={28},
  pages={1513--1521},
  year={2015},
  url={https://papers.nips.cc/paper_files/paper/2015/hash/92262bf907af914b95a0fc33c3f33bf6-Abstract.html}
}

@inproceedings{varici2021scalable,
  title={Scalable Intervention Target Estimation in Linear Models},
  author={Var{\i}c{\i}, Burak and Shanmugam, Karthikeyan and Sattigeri, Prasanna and Tajer, Ali},
  booktitle={Advances in Neural Information Processing Systems},
  volume={34},
  pages={1494--1505},
  year={2021},
  url={https://proceedings.neurips.cc/paper/2021/hash/0b94ce08688c6389ce7b68c52ce3f8c7-Abstract.html}
}

@inproceedings{yang2024learning,
  title={Learning Unknown Intervention Targets in Structural Causal Models from Heterogeneous Data},
  author={Yang, Yuqin and Salehkaleybar, Saber and Kiyavash, Negar},
  booktitle={Proceedings of the 27th International Conference on Artificial Intelligence and Statistics},
  volume={238},
  series={Proceedings of Machine Learning Research},
  pages={3187--3195},
  publisher={PMLR},
  year={2024},
  url={https://proceedings.mlr.press/v238/yang24d.html}
}

@inproceedings{orchard2025root,
  title={Root Cause Analysis of Outliers with Missing Structural Knowledge},
  author={Orchard, William Roy and Okati, Nastaran and Garrido Mejia, Sergio and Bl{\"o}baum, Patrick and Janzing, Dominik},
  booktitle={Advances in Neural Information Processing Systems},
  volume={38},
  pages={179490--179527},
  year={2025},
  url={https://papers.nips.cc/paper_files/paper/2025/hash/ec87ccda449e853c2876093d682cf3a5-Abstract-Conference.html}
}

@article{uhler2013geometry,
  title={Geometry of the faithfulness assumption in causal inference},
  author={Uhler, Caroline and Raskutti, Garvesh and B{\"u}hlmann, Peter and Yu, Bin},
  journal={The Annals of Statistics},
  volume={41},
  number={2},
  pages={436--463},
  year={2013},
  doi={10.1214/12-AOS1080},
  url={https://doi.org/10.1214/12-AOS1080}
}

@inproceedings{ebtekar2025toward,
  author = {Ebtekar, Aram and Wang, Yuhao and Janzing, Dominik},
  title = {Toward Universal Laws of Outlier Propagation},
  booktitle = {Conference on Uncertainty in Artificial Intelligence},
  year = {2025},
  series = {Proceedings of Machine Learning Research},
  volume = {286},
  pages = {1167--1183},
  eprint = {2502.08593},
  archivePrefix = {arXiv}
}

@inproceedings{suhr2026root,
  author = {Suhr, Hendrik and Kaltenpoth, David and Vreeken, Jilles},
  title = {Root Cause Analysis of Measurement and Mechanistic Anomalies},
  booktitle = {Advances in Neural Information Processing Systems},
  year = {2026},
  eprint = {2601.23026},
  archivePrefix = {arXiv}
}

@inproceedings{li2022causal,
  author = {Li, Mingjie and Li, Zeyan and Yin, Kanglin and Nie, Xiaohui and Zhang, Wenchi and Sui, Kaixin and Pei, Dan},
  title = {Causal Inference-Based Root Cause Analysis for Online Service Systems with Intervention Recognition},
  booktitle = {Proceedings of the 28th ACM SIGKDD Conference on Knowledge Discovery and Data Mining},
  year = {2022},
  doi = {10.1145/3534678.3539041}
}

@inproceedings{nagalapatti2025robust,
  author = {Nagalapatti, Lokesh and Srivastava, Ashutosh and Sarawagi, Sunita and Sharma, Amit},
  title = {Robust Root Cause Diagnosis using In-Distribution Interventions},
  booktitle = {International Conference on Learning Representations},
  year = {2025},
  eprint = {2505.00930},
  archivePrefix = {arXiv}
}

@inproceedings{strobl2022identifying,
  author = {Strobl, Eric V. and Lasko, Thomas A.},
  title = {Identifying Patient-Specific Root Causes of Disease},
  booktitle = {Proceedings of the 13th ACM International Conference on Bioinformatics, Computational Biology and Health Informatics},
  year = {2022},
  eprint = {2205.11627},
  archivePrefix = {arXiv}
}

@inproceedings{varici2022intervention,
  author = {Varici, Burak and Shanmugam, Karthikeyan and Sattigeri, Prasanna and Tajer, Ali},
  title = {Intervention Target Estimation in the Presence of Latent Variables},
  booktitle = {Conference on Uncertainty in Artificial Intelligence},
  year = {2022},
  series = {Proceedings of Machine Learning Research},
  volume = {180},
  pages = {2013--2023},
  url = {https://proceedings.mlr.press/v180/varici22a.html}
}

@inproceedings{squires2020permutation,
  author = {Squires, Chandler and Wang, Yuhao and Uhler, Caroline},
  title = {Permutation-Based Causal Structure Learning with Unknown Intervention Targets},
  booktitle = {Conference on Uncertainty in Artificial Intelligence},
  year = {2020},
  series = {Proceedings of Machine Learning Research},
  volume = {124},
  pages = {1039--1048},
  eprint = {1910.09007},
  archivePrefix = {arXiv}
}

@inproceedings{jaber2020causal,
  author = {Jaber, Amin and Kocaoglu, Murat and Shanmugam, Karthikeyan and Bareinboim, Elias},
  title = {Causal Discovery from Soft Interventions with Unknown Targets: Characterization and Learning},
  booktitle = {Advances in Neural Information Processing Systems},
  year = {2020},
  volume = {33},
  url = {https://proceedings.neurips.cc/paper_files/paper/2020/hash/6cd9313ed34ef58bad3fdd504355e72c-Abstract.html}
}

@article{mooij2020joint,
  author = {Mooij, Joris M. and Magliacane, Sara and Claassen, Tom},
  title = {Joint Causal Inference from Multiple Contexts},
  journal = {Journal of Machine Learning Research},
  year = {2020},
  volume = {21},
  pages = {1--108},
  eprint = {1611.10351},
  archivePrefix = {arXiv}
}

@inproceedings{perry2022causal,
  author = {Perry, Ronan and von K{\"u}gelgen, Julius and Sch{\"o}lkopf, Bernhard},
  title = {Causal Discovery in Heterogeneous Environments Under the Sparse Mechanism Shift Hypothesis},
  booktitle = {Advances in Neural Information Processing Systems},
  year = {2022},
  volume = {35},
  pages = {10904--10917},
  eprint = {2206.02013},
  archivePrefix = {arXiv}
}

@article{peters2016causal,
  author = {Peters, Jonas and B{\"u}hlmann, Peter and Meinshausen, Nicolai},
  title = {Causal inference by using invariant prediction: identification and confidence intervals},
  journal = {Journal of the Royal Statistical Society: Series B (Statistical Methodology)},
  year = {2016},
  volume = {78},
  pages = {947--1012},
  doi = {10.1111/rssb.12167}
}

@book{spirtes2000causation,
  author = {Spirtes, Peter and Glymour, Clark and Scheines, Richard},
  title = {Causation, Prediction, and Search},
  publisher = {MIT Press},
  year = {2000},
  edition = {Second}
}

@article{robins2003uniform,
  author = {Robins, James M. and Scheines, Richard and Spirtes, Peter and Wasserman, Larry},
  title = {Uniform consistency in causal inference},
  journal = {Biometrika},
  year = {2003},
  volume = {90},
  pages = {491--515},
  doi = {10.1093/biomet/90.3.491}
}

@article{zhang2008detection,
  author = {Zhang, Jiji and Spirtes, Peter},
  title = {Detection of Unfaithfulness and Robust Causal Inference},
  journal = {Minds and Machines},
  year = {2008},
  volume = {18},
  pages = {239--271},
  doi = {10.1007/s11023-008-9096-4}
}

@inproceedings{budhathoki2021why,
  title = {Why did the distribution change?},
  author = {Budhathoki, Kailash and Janzing, Dominik and Bl{\"o}baum, Patrick and Ng, Hoiyi},
  booktitle = {Proceedings of the 24th International Conference on Artificial Intelligence and Statistics},
  series = {Proceedings of Machine Learning Research},
  volume = {130},
  pages = {1666--1674},
  year = {2021},
  publisher = {PMLR},
  url = {https://proceedings.mlr.press/v130/budhathoki21a.html}
}

@inproceedings{eaton2007exact,
  title = {Exact {Bayesian} structure learning from uncertain interventions},
  author = {Eaton, Daniel and Murphy, Kevin},
  booktitle = {Proceedings of the Eleventh International Conference on Artificial Intelligence and Statistics},
  series = {Proceedings of Machine Learning Research},
  volume = {2},
  pages = {107--114},
  year = {2007},
  publisher = {PMLR},
  url = {https://proceedings.mlr.press/v2/eaton07a.html}
}

@article{taeb2024learning,
  title = {Learning and scoring {Gaussian} latent variable causal models with unknown additive interventions},
  author = {Taeb, Armeen and Gamella, Juan L. and Heinze-Deml, Christina and B{\"u}hlmann, Peter},
  journal = {Journal of Machine Learning Research},
  volume = {25},
  number = {293},
  pages = {1--68},
  year = {2024},
  url = {https://www.jmlr.org/papers/v25/22-0979.html}
}

@article{haavelmo1944probability,
  title = {The Probability Approach in Econometrics},
  author = {Haavelmo, Trygve},
  journal = {Econometrica},
  volume = {12},
  number = {Supplement},
  pages = {iii--vi+1--115},
  year = {1944},
  doi = {10.2307/1906935},
  url = {https://www.jstor.org/stable/1906935}
}

@inproceedings{kim2013root,
  title={Root Cause Detection in a Service-Oriented Architecture},
  author={Kim, Myunghwan and Sumbaly, Roshan and Shah, Sam},
  booktitle={Proceedings of the ACM SIGMETRICS International Conference on Measurement and Modeling of Computer Systems},
  pages={93--104},
  year={2013},
  publisher={ACM},
  doi={10.1145/2465529.2465753}
}

@inproceedings{assaad2023root,
  title={Root Cause Identification for Collective Anomalies in Time Series given an Acyclic Summary Causal Graph with Loops},
  author={Assaad, Charles K. and Ez-Zejjari, Imad and Zan, Lei},
  booktitle={Proceedings of the 26th International Conference on Artificial Intelligence and Statistics},
  series={Proceedings of Machine Learning Research},
  volume={206},
  pages={8395--8404},
  year={2023},
  publisher={PMLR},
  url={https://proceedings.mlr.press/v206/assaad23a.html}
}

@inproceedings{tao2024deepite,
  title={{DeepITE}: Designing Variational Graph Autoencoders for Intervention Target Estimation},
  author={Tao, Hongyuan and Yu, Hang and Li, Jianguo},
  booktitle={Advances in Neural Information Processing Systems},
  volume={37},
  pages={89978--90008},
  year={2024},
  doi={10.52202/079017-2857},
  url={https://proceedings.neurips.cc/paper_files/paper/2024/hash/a3cf318fbeec1126da21e9185ae9908c-Abstract-Conference.html}
}

@article{xie2024cloud,
  title={Cloud Atlas: Efficient Fault Localization for Cloud Systems using Language Models and Causal Insight},
  author={Xie, Zhiqiang and Zheng, Yujia and Ottens, Lizi and Zhang, Kun and Kozyrakis, Christos and Mace, Jonathan},
  journal={arXiv preprint arXiv:2407.08694},
  year={2024},
  url={https://arxiv.org/abs/2407.08694}
}

@inproceedings{tonon2025radice,
  title={{RADICE}: Causal Graph Based Root Cause Analysis for System Performance Diagnostic},
  author={Tonon, Andrea and Zhang, Meng and Caglayan, Bora and Shen, Fei and Gui, Tong and Wang, MingXue and Zhou, Rong},
  booktitle={2025 IEEE International Conference on Software Analysis, Evolution and Reengineering (SANER)},
  pages={465--475},
  year={2025},
  publisher={IEEE},
  doi={10.1109/SANER64311.2025.00050},
  url={https://arxiv.org/abs/2501.11545}
}

@inproceedings{shan2019diagnosis,
  title={{\(\epsilon\)}-Diagnosis: Unsupervised and Real-time Diagnosis of Small-window Long-tail Latency in Large-scale Microservice Platforms},
  author={Shan, Huasong and Chen, Yuan and Liu, Haifeng and Zhang, Yunpeng and Xiao, Xiao and He, Xiaofeng and Li, Min and Ding, Wei},
  booktitle={Proceedings of The World Wide Web Conference},
  pages={3215--3222},
  year={2019},
  publisher={ACM},
  doi={10.1145/3308558.3313653}
}

@inproceedings{wang2018direct,
  title={Direct Estimation of Differences in Causal Graphs},
  author={Wang, Yuhao and Squires, Chandler and Belyaeva, Anastasiya and Uhler, Caroline},
  booktitle={Advances in Neural Information Processing Systems},
  volume={31},
  year={2018},
  url={https://proceedings.neurips.cc/paper_files/paper/2018/hash/e1314fc026da60d837353d20aefaf054-Abstract.html}
}

@article{ghoshal2019direct,
  title={Direct Learning with Guarantees of the Difference {DAG} Between Structural Equation Models},
  author={Ghoshal, Asish and Bello, Kevin and Honorio, Jean},
  journal={arXiv preprint arXiv:1906.12024},
  year={2019},
  url={https://arxiv.org/abs/1906.12024}
}

@inproceedings{malik2024identifying,
  title={Identifying Causal Changes Between Linear Structural Equation Models},
  author={Malik, Vineet and Bello, Kevin and Ghoshal, Asish and Honorio, Jean},
  booktitle={Proceedings of the Fortieth Conference on Uncertainty in Artificial Intelligence},
  series={Proceedings of Machine Learning Research},
  volume={244},
  pages={2383--2398},
  year={2024},
  publisher={PMLR},
  url={https://proceedings.mlr.press/v244/malik24a.html}
}

@inproceedings{nguyen2024root,
  title={Root Cause Explanation of Outliers under Noisy Mechanisms},
  author={Nguyen, Phuoc and Tran, Truyen and Gupta, Sunil and Nguyen, Thin and Venkatesh, Svetha},
  booktitle={Proceedings of the AAAI Conference on Artificial Intelligence},
  volume={38},
  number={18},
  pages={20508--20515},
  year={2024},
  doi={10.1609/aaai.v38i18.30035},
  url={https://ojs.aaai.org/index.php/AAAI/article/view/30035}
}

@inproceedings{quintas2024multiply,
  title={Multiply-Robust Causal Change Attribution},
  author={Quintas-Martinez, Victor and Bahadori, Mohammad Taha and Santiago, Eduardo and Mu, Jeff and Heckerman, David},
  booktitle={Proceedings of the 41st International Conference on Machine Learning},
  volume={235},
  series={Proceedings of Machine Learning Research},
  pages={41821--41840},
  year={2024},
  publisher={PMLR},
  url={https://proceedings.mlr.press/v235/quintas-martinez24a.html}
}

@inproceedings{laurentino2026probabilities,
  title={Probabilities of Causation and Root Cause Analysis with Quasi-{Markovian} Models},
  author={Laurentino, Eduardo Rocha and Cozman, Fabio Gagliardi and Mau{\'a}, Denis Deratani and Lawand, Daniel Angelo Esteves and Coelho, Davi Goncalves Bezerra and Marques, Lucas Martins},
  booktitle={Intelligent Systems: 35th Brazilian Conference, BRACIS 2025},
  series={Lecture Notes in Computer Science},
  volume={16180},
  pages={362--376},
  year={2026},
  publisher={Springer},
  doi={10.1007/978-3-032-15984-7_25},
  url={https://doi.org/10.1007/978-3-032-15984-7_25}
}

@inproceedings{lin2024root,
  title={Root Cause Analysis in Microservice Using Neural {Granger} Causal Discovery},
  author={Lin, Cheng-Ming and Chang, Ching and Wang, Wei-Yao and Wang, Kuang-Da and Peng, Wen-Chih},
  booktitle={Proceedings of the AAAI Conference on Artificial Intelligence},
  volume={38},
  number={1},
  pages={206--213},
  year={2024},
  doi={10.1609/aaai.v38i1.27772},
  url={https://ojs.aaai.org/index.php/AAAI/article/view/27772}
}

@inproceedings{han2025root,
  title={Root Cause Analysis of Anomalies in Multivariate Time Series through {Granger} Causal Discovery},
  author={Han, Xiao and Absar, Saima and Zhang, Lu and Yuan, Shuhan},
  booktitle={The Thirteenth International Conference on Learning Representations},
  year={2025},
  url={https://proceedings.iclr.cc/paper_files/paper/2025/hash/6fde96479648d71e4fd9724374bf76eb-Abstract-Conference.html}
}

@inproceedings{lee2026root,
  title={Root Cause Analysis of Failures in Microservices via {Bayesian} Root Cause Discovery},
  author={Lee, Kenneth and Zhou, Zihan and Kocaoglu, Murat},
  booktitle={Proceedings of the 43rd International Conference on Machine Learning},
  volume={306},
  series={Proceedings of Machine Learning Research},
  pages={65277--65305},
  year={2026},
  publisher={PMLR},
  url={https://proceedings.mlr.press/v306/lee26bn.html}
}

@article{lin2026stablerca,
  title={{StableRCA}: Mechanism-Level Root Cause Analysis without Global Graph Discovery},
  author={Lin, Xiaoyu and Tagliapietra, Nicholas and Li, Kehan and Halilaj, Lavdim and Luettin, Juergen and Cui, Peng},
  journal={arXiv preprint arXiv:2606.05636},
  year={2026},
  doi={10.48550/arXiv.2606.05636},
  url={https://arxiv.org/abs/2606.05636}
}

@article{strobl2023heteroscedastic,
  title={Identifying patient-specific root causes with the heteroscedastic noise model},
  author={Strobl, Eric V. and Lasko, Thomas A.},
  journal={Journal of Computational Science},
  volume={72},
  pages={102099},
  year={2023},
  doi={10.1016/j.jocs.2023.102099},
  url={https://doi.org/10.1016/j.jocs.2023.102099}
}

@article{strobl2024counterfactual,
  title={Counterfactual formulation of patient-specific root causes of disease},
  author={Strobl, Eric V.},
  journal={Journal of Biomedical Informatics},
  volume={150},
  pages={104585},
  year={2024},
  doi={10.1016/j.jbi.2024.104585},
  url={https://doi.org/10.1016/j.jbi.2024.104585}
}

@article{jiang2024partial,
  title={Partial Cross Mapping Based on Sparse Variable Selection for Direct Fault Root Cause Diagnosis for Industrial Processes},
  author={Jiang, Qingchao and Jiang, Jiashi and Wang, Wenjing and Pan, Chunjian and Zhong, Weimin},
  journal={IEEE Transactions on Neural Networks and Learning Systems},
  volume={35},
  number={5},
  pages={6218--6230},
  year={2024},
  doi={10.1109/TNNLS.2023.3242361},
  url={https://doi.org/10.1109/TNNLS.2023.3242361}
}

@inproceedings{liu2021microhecl,
  title={{MicroHECL}: High-Efficient Root Cause Localization in Large-Scale Microservice Systems},
  author={Liu, Dewei and He, Chuan and Peng, Xin and Lin, Fan and Zhang, Chenxi and Gong, Shengfang and Li, Ziang and Ou, Jiayu and Wu, Zheshun},
  booktitle={2021 IEEE/ACM 43rd International Conference on Software Engineering: Software Engineering in Practice (ICSE-SEIP)},
  pages={338--347},
  year={2021},
  publisher={IEEE},
  doi={10.1109/ICSE-SEIP52600.2021.00043},
  url={https://doi.org/10.1109/ICSE-SEIP52600.2021.00043}
}

@inproceedings{luo2014correlating,
  author = {Luo, Chen and Lou, Jian-Guang and Lin, Qingwei and Fu, Qiang and Ding, Rui and Zhang, Dongmei and Wang, Zhe},
  title = {Correlating Events with Time Series for Incident Diagnosis},
  booktitle = {Proceedings of the 20th ACM SIGKDD International Conference on Knowledge Discovery and Data Mining},
  pages = {1583--1592},
  year = {2014},
  doi = {10.1145/2623330.2623374}
}

@inproceedings{zeng2014mining,
  author = {Zeng, Chunqiu and Tang, Liang and Li, Tao and Shwartz, Larisa and Grabarnik, Genady Ya.},
  title = {Mining Temporal Lag from Fluctuating Events for Correlation and Root Cause Analysis},
  booktitle = {10th International Conference on Network and Service Management (CNSM) and Workshop},
  pages = {19--27},
  year = {2014},
  doi = {10.1109/CNSM.2014.7014137}
}

@inproceedings{wang2020rootcause,
  author = {Wang, Lingzhi and Zhao, Nengwen and Chen, Junjie and Li, Pinnong and Zhang, Wenchi and Sui, Kaixin},
  title = {Root-Cause Metric Location for Microservice Systems via Log Anomaly Detection},
  booktitle = {2020 IEEE International Conference on Web Services (ICWS)},
  pages = {142--150},
  year = {2020},
  doi = {10.1109/ICWS49710.2020.00026}
}

\clearpage
\appendix

\begin{center}
    {\Large\bfseries APPENDIX}
\end{center}

\section{Why the intercept can be omitted when studying root cause identifiability}
\label{app:zero-intercept}

We explain why assuming $b=\mathbf{0}_p$ in model~\eqref{eq:linearSEMobsint} entails no loss of generality when studying the identifiability of root causes at the population level.

Fix a realization of the entire noise vector $\varepsilon$ and consider the two observational linear SEMs
\[
    X\leftarrow b+BX+\varepsilon,
    \qquad
    Y\leftarrow BY+\varepsilon,
\]
where variables are generated in the same causal order, using the same coefficient matrix $B$ and noise realization.
Then we have
\[
    X-Y=(I-B)^{-1}b=\mathbb E[X].
\]

Similarly, fix a realization of the entire noise vector $\varepsilon^I$ and consider the two interventional linear SEMs
\[
    X^I\leftarrow b+BX^I+\varepsilon^I+\rho\delta,
    \qquad
    Y^I\leftarrow BY^I+\varepsilon^I+\rho\delta,
\]
where the same intervention shifts are added at the same nodes in both generating processes.
We have
\[
    X^I-Y^I=(I-B)^{-1}b=\mathbb E[X].
\]
Consequently,
\[
    (X-\mathbb E[X],\;X^I-\mathbb E[X]) = (Y,Y^I).
\]
Therefore, subtracting the observational mean $\mathbb E[X]$ from both observational and interventional data generated by linear SEMs with a common intercept gives exactly the same realizations as generating data from the corresponding zero-intercept models, using the same structural noises and intervention shifts.
Since $\mathbb E[X]$ is determined by the observational distribution and this centering preserves the root-cause set, it is sufficient to consider linear SEMs without intercepts when studying the identifiability of root causes at the population level.

\section{An example of algorithm failure under Assumption~\ref{ass:RCalwaysAberrant-linear} alone}
\label{app:algorithm-failure-without-ass2}

Assumption~\ref{ass:RCalwaysAberrant-linear} alone does not guarantee exact recovery by Algorithm~\ref{alg:RCD_resi_multirc}. To illustrate this, consider the observational SEM
\[
\begin{aligned}
X_1&\leftarrow\epsilon_1,\\
X_2&\leftarrow X_1+\epsilon_2,\\
X_3&\leftarrow X_2+\epsilon_3,\\
X_4&\leftarrow-2X_1+X_3+\epsilon_4,
\end{aligned}
\]
where $\epsilon_1,\dots,\epsilon_4$ are independent standard Gaussian variables. The interventional model has the same coefficients and noise distribution, with $\rho=1$ and $\delta=(1,0,1,0)^\top$. Thus, the true root-cause set is $R=\{1,3\}$. The observational and interventional means and the observational covariance matrix are
\[
\mu_X=\mathbf{0}_4,\qquad
\mu_{X^I}=(1,1,2,0)^\top,\qquad
\Sigma=
\begin{pmatrix}
1&1&1&-1\\
1&2&2&0\\
1&2&3&1\\
-1&0&1&4
\end{pmatrix}.
\]

Using these quantities to compute the residual means over all conditioning sets gives
\[
\min_{C\subseteq\{2,3,4\}}M_{1\mid C}=\frac{1}{11}>0,
\qquad
\min_{C\subseteq\{1,2,4\}}M_{3\mid C}=\frac{1}{3}>0.
\]
Hence, Assumption~\ref{ass:RCalwaysAberrant-linear} holds. However, Assumption~\ref{ass:nonRC-linear} fails for $j=4$ and $C=\emptyset$: although $X_4$ is a descendant of both root causes, its interventional mean is zero because the intervention effects cancel, giving $(\mu_{X^I})_4=-2(\mu_{X^I})_1+(\mu_{X^I})_3=0$.

Algorithm~\ref{alg:RCD_resi_multirc} therefore initializes $N=\{4\}$ and $A=\{1,2,3\}$. Variable $4$ is consequently included in every subsequent conditioning set. Whenever $X_2$ is checked after initialization, its conditioning set must be one of the sets in the following table:
\[
\begin{array}{c|cccc}
C & \{4\} & \{1,4\} & \{3,4\} & \{1,3,4\}\\ \hline
M_{2\mid C} & 1 & -\frac{1}{3} & -\frac{5}{11} & -\frac{1}{2}
\end{array}
\]
All these residual means are nonzero, so $X_2$ can never be screened out. In particular, its residual mean remains nonzero even after both true root causes have been added to $R_{\cur}$. Since Assumption~\ref{ass:RCalwaysAberrant-linear} also prevents $X_1$ and $X_3$ from being screened out, every terminal path must include all three variables as candidate root causes. Once all three have been added, the remaining response set is empty. The algorithm therefore returns $\{1,2,3\}$ instead of $R=\{1,3\}$.

Note that this failure does not contradict the identifiability result under Assumption~\ref{ass:RCalwaysAberrant-linear}. The identification procedure in the proof of Theorem~\ref{thm:ident} considers all variable orderings. In particular, the causal ordering $(1,2,3,4)$ yields
\[
\bigl(
M_{1\mid\emptyset},
M_{2\mid\{1\}},
M_{3\mid\{1,2\}},
M_{4\mid\{1,2,3\}}
\bigr)
=(1,0,1,0),
\]
which correctly recovers $R=\{1,3\}$.

Algorithm~\ref{alg:RCD_resi_multirc}, however, restricts the search through its screening decisions. In this example, the initial screening places variable $4$ in $N$, so all variable orderings represented by its search paths begin with $4$. Consequently, the successful ordering $(1,2,3,4)$ is excluded from the search. Thus, the root-cause set remains identifiable under Assumption~\ref{ass:RCalwaysAberrant-linear}, even though Algorithm~\ref{alg:RCD_resi_multirc} fails to recover it.

\section{Additional algorithms}

\subsection{Population version of the multiple linear RCD with greedy pre-screening}
\label{app:greedy-prescreen-algo}
We present the population version of the multiple root cause discovery procedure with greedy pre-screening for linear SEMs in Algorithm~\ref{alg:RCD-greedy-prescreen}.

\begin{algorithm}[t]
\caption{Multiple linear RCD with greedy pre-screening (population version)}
\label{alg:RCD-greedy-prescreen}
\begin{algorithmic}[1]
\small
\Input The observational and interventional means $\mu_X,\mu_{X^I}$, and the observational covariance matrix $\Sigma$.
\Output A root-cause set.
\State $A\gets\{j\in[p]:(\mu_{X^I})_j\neq(\mu_X)_j\}$, $N\gets[p]\setminus A$.
\State $R_{\mathrm{greedy}}\gets\emptyset$, $C\gets N$, $D\gets A$.
\While{$D\neq\emptyset$}
    \For{$k\in D$}
        \State $Z_k(C,D) = \{j\in D\setminus\{k\}:M_{j\mid C\cup\{k\}}=0\}$.
    \EndFor
    \State Choose $k_*\in\arg\max_{k\in D}|Z_k(C,D)|$. 
    \State $Z\gets Z_{k_*}(C,D)$.
    \State $R_{\mathrm{greedy}}\gets R_{\mathrm{greedy}}\cup\{k_*\}$.
    \State $C\gets C\cup\{k_*\}\cup Z$, $D\gets D\setminus(\{k_*\}\cup Z)$.
\EndWhile
\State Run Algorithm~\ref{alg:RCD_resi_multirc} with the following changes:
\Statex \quad Initialize $\mathcal F_1\gets\{(\{k\},N\cup\{k\},A\setminus\{k\}):k\in R_{\mathrm{greedy}}\}$.
\Statex \quad Restrict the loop over $k\in A_{\cur}$ to $k\in A_{\cur}\cap R_{\mathrm{greedy}}$.
\State \Return the root-cause set returned by this restricted search.
\end{algorithmic}
\end{algorithm}


\subsection{Fallback scoring}
\label{app:fallback-scoring}

We provide the procedure for assigning fallback scores to variables with zero path-based scores in Algorithm~\ref{alg:fallback_score}.

\begin{algorithm}[htbp!]
\caption{Fallback scores}
\label{alg:fallback_score}
\footnotesize
\begin{algorithmic}[1]
\Input Nonnegative initial scores $\widehat S=(\widehat S_1,\ldots,\widehat S_p)$ and marginal $z$-scores $\widehat Z=(\widehat Z_1,\ldots,\widehat Z_p)$.
\Output Updated scores $\widehat S=(\widehat S_1,\ldots,\widehat S_p)$.

\State $I_0\gets\{i\in[p]:\widehat S_i=0\}$ and $I_1\gets[p]\setminus I_0$.
\If{$I_0=\emptyset$}
    \State \Return $\widehat S_1,\ldots,\widehat S_p$.
\EndIf
\State $\widehat c_{\min}\gets
\begin{cases}
1, & I_1=\emptyset,\\
\frac12\min_{j\in I_1}\widehat S_j, & I_1\neq\emptyset.
\end{cases}$
\For{$i\in I_0$}
    \State $\widehat w_i\gets
    \begin{cases}
    \displaystyle\frac{\widehat Z_i^2}{\sum_{j\in I_0}\widehat Z_j^2},
    & \sum_{j\in I_0}\widehat Z_j^2>0,\\[6pt]
    \displaystyle\frac{1}{|I_0|},
    & \sum_{j\in I_0}\widehat Z_j^2=0.
    \end{cases}$
    \State $\widehat S_i\gets\widehat w_i\widehat c_{\min}$.
\EndFor
\State \Return $\widehat S_1,\ldots,\widehat S_p$.
\end{algorithmic}
\end{algorithm}

\subsection{Score version of the multiple linear RCD with greedy pre-screening}
\label{app:greedy-prescreen-algo_score}
We present the score version of the multiple root cause discovery procedure with greedy pre-screening for linear SEMs in Algorithm~\ref{alg:RCD-greedy-prescreen-score}.

\begin{algorithm}[htbp!]
\caption{Multiple linear RCD with greedy pre-screening (scoring version)}
\label{alg:RCD-greedy-prescreen-score}
\scriptsize
\begin{algorithmic}[1]
\Input Observational samples $\bx_1,\ldots,\bx_n\in\bbR^p$, one interventional sample $\bx^I\in\bbR^p$, positive thresholds $\Omega=\{\omega_1,\ldots,\omega_L\}$, and a local score $G_t$ chosen as either~\eqref{def:G1} or~\eqref{def:G2}.
\Output Root-cause scores $\whS^{\rm rc}_1,\ldots,\whS^{\rm rc}_p$.

\State Estimate $\whmu_X$ and $\whSigma$ from the observational samples.
\For{$\omega\in\Omega$}
    \State $\widehat A_0\gets\{i\in[p]:\whM_{i\mid\emptyset}>\omega\}$, $\widehat N_0\gets[p]\setminus\widehat A_0$.
    \State $\widehat R_{\mathrm{greedy}}(\omega)\gets\emptyset$, $C\gets\widehat N_0$, $D\gets\widehat A_0$.
    \While{$D\neq\emptyset$}
        \For{$k\in D$}
            \State $\widehat N_k\gets\{j\in D\setminus\{k\}:\whM_{j\mid C\cup\{k\}}\le\omega\}$.
        \EndFor
        \State Choose $k_*\in\arg\max_{k\in D}|\widehat N_k|$. 
        \State $\widehat R_{\mathrm{greedy}}(\omega)\gets\widehat R_{\mathrm{greedy}}(\omega)\cup\{k_*\}$.
        \State $C\gets C\cup\{k_*\}\cup\widehat N_{k_*}$, $D\gets D\setminus(\{k_*\}\cup\widehat N_{k_*})$.
    \EndWhile
\EndFor

\State Run Algorithm~\ref{alg:RCD_resi_multirc_score} from the original data with the following changes for each threshold $\omega$:
\Statex \quad Initialize $\widehat{\mathcal F}_1\gets\{((k),\widehat N_0\cup\{k\},\widehat A_0\setminus\{k\},()):k\in\widehat R_{\mathrm{greedy}}(\omega)\}$.
\Statex \quad Consider only $k\in\widehat A_{\rm cur}\cap\widehat R_{\mathrm{greedy}}(\omega)$ when adding a candidate to $\widehat R_{\rm cur}$.
\Statex \quad Restrict the search depth to $\ell=1,\ldots,|\widehat R_{\mathrm{greedy}}(\omega)|$.
\State \Return the scores returned by this restricted scoring procedure.
\end{algorithmic}
\end{algorithm}




\section{Extension to nonparametric settings (Section~\ref{sec:nonparam})}\label{app:nonparam}

\begin{algorithm}[htbp]
	\caption{\textsc{Aberrant test}}
	\label{alg:abt}
	\begin{algorithmic}[1]
		\Input Disjoint conditioning and test sets $C,D\subseteq[p]$, observational and interventional distributions. 
        \Output Aberrant set $A$ and normal set $N$.
        \State $A\gets\emptyset$.
        \ForAll{$j\in D$}
            \If{$f^I(x_j\given x_C)\ne f(x_j\given x_C)$}
                \State $A\gets A\cup\{j\}$.
            \EndIf
        \EndFor
        \State \Return $(A,D\setminus A)$.
	\end{algorithmic}
\end{algorithm}

We use the densities in~\eqref{eq:nonparametric-modularity}. Conditional equality means equality almost everywhere as a function of both the tested and conditioning variables. The population test is given in Algorithm~\ref{alg:abt}.

\begin{assumption}\label{ass:np:rc}
For every $r\in R$ and every $C\subseteq[p]\setminus\{r\}$, including $C=\emptyset$,
$f^I(x_r\given x_C)\ne f(x_r\given x_C)$.
\end{assumption}

\begin{assumption}\label{ass:np:nonrc}
For every $j\notin R$ and every $C\subseteq\ND(j)$, including $C=\emptyset$, if there exists $r\in(\An(j)\cap R)\setminus C$ that is not $d$-separated from $j$ by $C$, then
$f^I(x_j\given x_C)\ne f(x_j\given x_C)$.
\end{assumption}

These assumptions are imposed on conditional distributions and are distinct from Assumptions~\ref{ass:RCalwaysAberrant-linear} and~\ref{ass:nonRC-linear}, which concern linear regression residuals. In general, a nonzero residual mean need not imply a change in the corresponding conditional distribution. We therefore do not claim that the conditional noncancellation assumptions are weaker than the linear ones.

\begin{lemma}\label{lem:nonparametric-ancestral-invariance}
Let $C\subseteq[p]$ be ancestral and let $j\notin C\cup R$. If $\An(j)\cap R\subseteq C$, then
$f^I(x_j\given x_C)=f(x_j\given x_C)$.
\end{lemma}
\begin{proof}
Set $H=(\An(j)\cup\{j\})\setminus C$. The set $C\cup H$ is ancestral, $H\cap R=\emptyset$, and every parent of a node in $H$ belongs to $C\cup H$. Marginalizing a DAG factorization to an ancestral set leaves the product of its conditionals. Since $C$ is also ancestral, divide the factorization for $C\cup H$ by that for $C$, obtaining 
\[
    f^I(x_H\given x_C)
    =\prod_{h\in H} f_h(x_h\given x_{\Pa(h)})
    =f(x_H\given x_C).
\]
Here every factor indexed by $H$ is unchanged because $H\cap R=\emptyset$. Integrating out $H\setminus\{j\}$ concludes the proof.
\end{proof}
\begin{theorem}[Identifiability in nonparametric settings]\label{thm:generic-oracle-recovery}
Under Assumptions~\ref{ass:np:rc} and~\ref{ass:np:nonrc}, Algorithm~\ref{alg:multi-root-search-generic} returns $R$.
\end{theorem}
\begin{proof}
Write $K=|R|$. If $K=0$, every mechanism is unchanged, so the initial test returns an empty aberrant set and the algorithm returns $R=\emptyset$. Suppose henceforth that $K\ge1$.

At level $0$, Assumption~\ref{ass:np:rc} detects every root cause. Any non-root cause with a root-cause ancestor has an unblocked directed path from that ancestor when nothing is conditioned on, so Assumption~\ref{ass:np:nonrc} detects it. A node with no root-cause ancestor and not in $R$ has the same marginal distribution in both regimes by Lemma~\ref{lem:nonparametric-ancestral-invariance} with $C=\emptyset$. Thus the initially aberrant set is $\De(R)$.

Assumption~\ref{ass:np:rc} also prevents any unselected root cause from being screened out at a subsequent state. Since a state at level $\ell$ has exactly $\ell$ selected nodes, no state below level $K$ can terminate, and any terminating state at level $K$ must select exactly $R$.

To show that such a state exists, use the graph construction from the proof of Theorem~\ref{thm:validity-multiRCD-linear}: begin with $R_1=R$, set $V_k=\De(R_k)$, choose $r_k\in R_k$ with no ancestor in $V_k$, and put
\[
\begin{aligned}
    R_{k+1}&=R_k\setminus\{r_k\},&
    N_k&=V_k\setminus(V_{k+1}\cup\{r_k\}),\\
    C_k&=([p]\setminus V_k)\cup\{r_k\},&
    D_k&=V_k\setminus\{r_k\}.
\end{aligned}
\]
Each $C_k$ is ancestral and avoids the descendants of every root cause in $R_{k+1}$, as shown in that proof. For $i\in N_k$, all root-cause ancestors of $i$ are in $C_k$, and $i\notin R$; Lemma~\ref{lem:nonparametric-ancestral-invariance} gives equality of its conditional distributions given $C_k$. If $i\in V_{k+1}\cap R$, its conditional distributions differ by Assumption~\ref{ass:np:rc}. Finally, if $i\in V_{k+1}\setminus R$, choose $u\in R_{k+1}\cap\An(i)$. A directed path from $u$ to $i$ lies entirely outside $C_k$, because $C_k\cap\De(u)=\emptyset$. It is therefore unblocked given $C_k$. Also $C_k\subseteq\ND(i)$, since $C_k$ is ancestral and $i\notin C_k$. Assumption~\ref{ass:np:nonrc} consequently gives different conditional distributions for $i$.

The test at $(\{r_1,\ldots,r_k\},C_k,D_k)$ thus returns $N_k$ as normal and $V_{k+1}$ as aberrant. The initial test generates the state for $k=1$, and choosing $r_{k+1}$ after the test at level $k<K$ generates the next such state. At level $K$, $V_{K+1}=\emptyset$, so this path terminates with $R$. The loop processes level $K$ even when $K=K_{\max}$, completing the proof.
\end{proof}

\section{Proofs}
\subsection{Proof of Theorem~\ref{thm:CholeskyEquiResidual}}\label{app:CholeskyEquiResidual}
\begin{proof}[Proof of Theorem~\ref{thm:CholeskyEquiResidual}]

    Recall that $\wtB\in\bbR^{p\times p}$ is strictly lower triangular, with $\wtB_{k,[k-1]}=\Sigma_{k,[k-1]}\Sigma_{[k-1],[k-1]}^{-1}$ for $k=2,\dots,p$, and all other entries zero.
	Define the residual $\wterr_1 = X_1$, and for $ k \geq 2$, let
	\[
	\wterr_k = X_k - \wtB_{k,[k-1]} X_{[k-1]},
	\]
	whose matrix form is $\wterr  = X - \wtB X$.
    By definition, for \(j=2,\dots,p\), we have
    \begin{align*}
    \Cov(\wterr_j,X_{[j-1]})
    &=\Cov\bigl(X_j-\wtB_{j,[j-1]}X_{[j-1]},X_{[j-1]}\bigr)\\
    &=\Sigma_{j,[j-1]}
      -\wtB_{j,[j-1]}\Sigma_{[j-1],[j-1]}\\
    &=\Sigma_{j,[j-1]}
      -\Sigma_{j,[j-1]}\Sigma_{[j-1],[j-1]}^{-1}
       \Sigma_{[j-1],[j-1]}\\
    &=0.
    \end{align*}
    For $i<j$, $\wterr_i$ is a linear combination of $X_1,\dots,X_i$, all of which are uncorrelated with $\wterr_j$. Hence, $\Cov(\wterr_i,\wterr_j)=0$ for $i<j$, and by symmetry, this holds for all $i\neq j$.
    Therefore, $\Cov(\wterr)=\wtD_\epsilon$ is diagonal, with $(\wtD_\epsilon)_{kk}=\Var(\wterr_k)$.
	Hence,
	\[
	\Sigma =\Cov(X) = \Cov((I-\wtB)^{-1}\wterr) = (I-\wtB)^{-1}\wtD_\epsilon (I-\wtB)^{-\top}.
	\]
    Since $\Sigma\succ0$, all regression residual variances are positive. Thus $(I-\wtB)^{-1}\wtD_\epsilon^{1/2}$ is lower triangular with positive diagonal, and uniqueness of the Cholesky decomposition gives
	\[
	L_{X}= (I-\wtB)^{-1}\wtD_\epsilon^{1/2}.
	\]
	Therefore,
	\[
	\xi =  L_{X}^{-1} \mu_{X^{I} } = \wtD_\epsilon^{-1/2} (I-\wtB) \mu_{X^{I} } = \wtD_\epsilon^{-1/2} ( \mu_{X^{I} } -\wtB  \mu_{X^{I} }),
	\]
    with $\widetilde{D}=\widetilde{D}_{\epsilon}^{-1/2}$.
\end{proof}

\subsection{Proof of Proposition~\ref{prop:dfct}}\label{app:dfct}

\begin{proof}[Proof of Proposition~\ref{prop:dfct}]
Since $G$ and $\widetilde G$ are Markov equivalent, there exist
two linear Gaussian SEMs whose induced DAGs are $G$ and
$\widetilde G$, respectively, and whose observational distributions
are identical \citep{chickering2002optimal,meek1995strong}.
Write these SEMs as
\[
    X\leftarrow BX+\epsilon,
    \qquad
    \widetilde X\leftarrow\widetilde B\widetilde X
        +\widetilde\epsilon,
\]
with independent mean-zero Gaussian noise coordinates within each model,
and denote their common observational distribution by
$\mathcal N(\mathbf{0}_p,\Sigma)$, where $\Sigma\succ0$.

Since the graphs are different and have the same skeleton,
there exist nodes $j,k$ such that $j\to k$ is an edge in $G$
and $k\to j$ is an edge in $\widetilde G$.
Let $e_j\in\bbR^p$ have its $j$-th entry equal to one and all
other entries equal to zero. Define
\[
    \delta=(I-B)e_j,
    \qquad
    \widetilde\delta=(I-\widetilde B)e_j.
\]
Both intervention vectors are nonzero because
$\delta_j=\widetilde\delta_j=1$.
Moreover,
\[
    \delta_k=-B_{kj}\neq0,
    \qquad
    \widetilde\delta_k=-\widetilde B_{kj}=0.
\]
Hence, $\supp(\delta)\neq\supp(\widetilde\delta)$.

Now consider the interventional SEMs
\[
    X^I\leftarrow BX^I+\epsilon^I+\rho\delta,
    \qquad
    \widetilde X^I\leftarrow
        \widetilde B\widetilde X^I+\widetilde\epsilon^I
        +\rho\widetilde\delta,
\]
where the interventional noise vectors have the same distributions
as their observational counterparts.
For any common intervention strength $\rho\neq0$,
\[
    \E[X^I]
    =\rho(I-B)^{-1}\delta
    =\rho e_j
    =\rho(I-\widetilde B)^{-1}\widetilde\delta
    =\E[\widetilde X^I].
\]
Since additive mean-shift interventions leave the covariance matrices
unchanged, both interventional distributions are
$\mathcal N(\rho e_j,\Sigma)$.
Thus, the two models have identical observational and interventional
distributions but different root-cause sets.
\end{proof}

\subsection{Proof of Theorem~\ref{thm:ident}}\label{app:ident}

\begin{proof}[Proof of Theorem~\ref{thm:ident}]
Recall that, for nonempty $C\subseteq[p]\setminus\{j\}$,
$M_{j\mid C}=(\mu_{X^I})_j-\beta_{j\mid C}^{\top}(\mu_{X^I})_C$,
where $\beta_{j\mid C}=\Sigma_{CC}^{-1}\Sigma_{Cj}$,
and $M_{j\mid\emptyset}=(\mu_{X^I})_j$.

For each ordering $\pi=(\pi_1,\dots,\pi_p)$, let
$C_{\pi,j}=\{\pi_1,\dots,\pi_{j-1}\}$, with $C_{\pi,1}=\emptyset$,
and define
\[
    S_\pi
    =\{\pi_j:M_{\pi_j\mid C_{\pi,j}}\neq0,\ j\in[p]\}.
\]
Each set $S_\pi$ is determined by $\Sigma$ and $\mu_{X^I}$.
We show that any ordering minimizing $|S_\pi|$ yields $S_\pi=R$.

First, Assumption~\ref{ass:RCalwaysAberrant-linear} implies that
every root cause has a nonzero residual mean under every ordering.
Thus,
\[
    R\subseteq S_\pi
    \qquad\text{for every ordering }\pi.
\]

Next, consider a causal ordering $\pi$.
The observational noise $\epsilon_{\pi_j}$ is uncorrelated with
all variables preceding $X_{\pi_j}$, since these variables are
linear combinations of noise terms other than $\epsilon_{\pi_j}$.
Consequently, in the population regression of $X_{\pi_j}$ on
$X_{C_{\pi,j}}$, the coefficient of $X_k$ is the structural
coefficient $B_{\pi_j k}$ for $k\in\Pa(\pi_j)$ and is zero
for all other $k\in C_{\pi,j}$.
Therefore,
\[
\begin{aligned}
    M_{\pi_j\mid C_{\pi,j}}
    &=\E\!\left[
        X_{\pi_j}^I
        -\sum_{k\in\Pa(\pi_j)}B_{\pi_j k}X_k^I
      \right]\\
    &=\E[\epsilon_{\pi_j}^I]+\rho\delta_{\pi_j}
      =\rho\delta_{\pi_j}.
\end{aligned}
\]
Since $\rho\neq0$, this gives $S_\pi=R$ for a causal ordering.

It follows that $\min_\pi|S_\pi|=|R|$.
Because every $S_\pi$ contains $R$, every minimizing ordering
has $S_\pi=R$.
Hence, by considering all orderings and selecting $S_\pi$ with
the smallest cardinality, we recover the root-cause set $R$,
which proves identifiability.
\end{proof}

\subsection{Proof of Theorem~\ref{thm:validity-multiRCD-linear}}\label{app:validity-multiRCD-linear}

We first present a proposition describing when the observational and interventional models share the same structural relationship between a response set and a appropriate conditioning set. This result applies to both linear and nonparametric SEMs. We then use a lemma to connect this relationship to the population linear regression coefficients.

\begin{proposition}[Structural invariance]\label{prop:nonRC-linear1}
Consider observational and interventional SEMs on the same DAG,
\[
X_j\leftarrow g_j(X_{\Pa(j)},\err_j),
\qquad
X_j^I\leftarrow g_j^I(X_{\Pa(j)}^I,\err_j^I),
\]
where the noise vectors $\err$ and $\err^I$ have the same distribution and $g_j^I=g_j$ for every $j\notin R$. Let $C\subseteq[p]$ be ancestral, meaning that $\An(C)\subseteq C$, and let $J\subseteq[p]\setminus(C\cup R)$ satisfy $\An(J)\cap R\subseteq C$. Set $H=(\An(J)\cup J)\setminus C$. Then there exists a common measurable function $G_{J\mid C}$ such that
\[
X_J=G_{J\mid C}(X_C,\err_H),
\qquad
X_J^I=G_{J\mid C}(X_C^I,\err_H^I).
\]
In addition, if $\err_H$ is independent of $\err_C$, then the observational and interventional conditional distributions are the same.
In particular, this conditional-distribution conclusion holds when the noise variables are mutually independent.
\end{proposition}

\begin{proof}
By construction, $H\cap R=\emptyset$, and every parent of a node in $H$ belongs to $C\cup H$. Therefore, the structural functions at all nodes in $H$ are unchanged between the observational and interventional models. Recursively substituting their structural equations, while leaving the variables in $C$ as inputs, gives the same function $G_{J\mid C}$ in both regimes.

For the conditional-distribution conclusion, ancestry of $C$ implies that $X_C$ is a function only of $\err_C$, and similarly $X_C^I$ is a function only of $\err_C^I$. If $\err_H$ is independent of $\err_C$, then $\err_H$ is independent of $X_C$. Since the two noise vectors have the same distribution, the corresponding independence also holds in the interventional model. Consequently, conditioning on $X_C=x_C$ or $X_C^I=x_C$ leaves the distribution of the noise input to $G_{J\mid C}$ unchanged. Observational and interventional conditional distributions are therefore the same.
\end{proof}

The shared structural representation in Proposition~\ref{prop:nonRC-linear1} does not require independent noises. For the linear model, the following lemma identifies its coefficient on the conditioning variables with the observational regression coefficient.

\begin{lemma}[Observational regression on an ancestral set]\label{lem:ancestral-block-regression}
Consider the observational linear SEM in~\eqref{eq:linearSEMobsint} with $b=\mathbf{0}_p$. Let $C\subseteq[p]$ be ancestral, let $i\notin C$, and set $H=(\An(i)\cup\{i\})\setminus C$. The function obtained by recursively substituting the observational structural equations has the form
\[
G_{i\mid C}(x_C,e_H)
=
\beta_{i\mid C}^{\top}x_C+\iota_{i\mid C}(e_H),
\]
where $\beta_{i\mid C}=\Sigma_{CC}^{-1}\Sigma_{Ci}$ for nonempty $C$, and $\iota_{i\mid C}$ is a linear function satisfying
\[
\E[\iota_{i\mid C}(\err_H)]=0.
\]
For $C=\emptyset$, the first term is omitted.
\end{lemma}

\begin{proof}
Every parent of a node in $H$ belongs to $C\cup H$. Thus the observational structural equations restricted to $H$ give
\[
X_H=B_{HH}X_H+B_{HC}X_C+\err_H.
\]
Since the graph is acyclic, $I-B_{HH}$ is invertible. Writing $U_H=(I-B_{HH})^{-1}$ yields
\[
X_H=U_H B_{HC}X_C+U_H\err_H.
\]
Ancestry of $C$ also gives
\[
X_C=(I-B_{CC})^{-1}\err_C.
\]
Since $H$ and $C$ are disjoint and the noise covariance is diagonal, $\Cov(\err_H,X_C)=0$. Therefore, the coefficient of $X_C$ in the row corresponding to $i$ is exactly the population linear regression coefficient:
\[
\beta_{i\mid C}^{\top}
=
(U_H)_{i,H}B_{HC}.
\]
Here the rows and columns of $U_H$ are indexed by the nodes in $H$. Taking
\[
\iota_{i\mid C}(e_H)=(U_H)_{i,H}e_H
\]
gives the stated representation. Its expectation is zero because the noises have mean zero. For $C=\emptyset$, the same argument applies with the first term omitted.
\end{proof}

We now combine Proposition~\ref{prop:nonRC-linear1} and Lemma~\ref{lem:ancestral-block-regression} to prove the theorem. Only the structural representation in the proposition is needed for the linear result, so the standing assumption of uncorrelated noises is sufficient.

\begin{proof}[Proof of Theorem~\ref{thm:validity-multiRCD-linear}]
Write $K=|R|$. A variable that is neither a root cause nor a descendant of a root cause has zero mean shift. Assumptions~\ref{ass:RCalwaysAberrant-linear} and~\ref{ass:nonRC-linear}, applied with an empty conditioning set, therefore give
\[
A=\De(R),
\qquad
N=\ND(R).
\]
If $A=\emptyset$, then $R=\emptyset$ and the algorithm returns $R$. If $|A|=1$, then $A=R$ and the initial singleton return is correct. We henceforth consider $|A|\geq2$.

At every search state, each root cause is either already in $R_{\cur}$ or remains in $D_{\cur}$, since Assumption~\ref{ass:RCalwaysAberrant-linear} prevents an unselected root cause from being screened out. Every state in $\mathcal F_\ell$ has exactly $\ell$ selected candidates. Thus, no state at a level $\ell<K$ can terminate, and any terminating state at level $K$ must have $R_{\cur}=R$.

It remains to construct a search path that terminates with exactly $R$. Set
\[
R_1=R,
\qquad
V_1=\De(R),
\qquad
N_0=[p]\setminus V_1.
\]
For $k=1,\dots,K$, choose $r_k\in V_k$ with no ancestor in $V_k$, and define
\[
R_{k+1}=R_k\setminus\{r_k\},
\qquad
V_{k+1}=\De(R_{k+1}),
\qquad
N_k=V_k\setminus(V_{k+1}\cup\{r_k\}).
\]
Such a node exists by acyclicity and belongs to $R_k$, because every node in $V_k\setminus R_k$ has an ancestor in $R_k\subseteq V_k$. The following disjoint sets partition $[p]$:
\[
N_0,\{r_1\},N_1,\dots,\{r_K\},N_K \,.
\]
For each $k$, define
\[
\begin{aligned}
C_k
&=([p]\setminus V_k)\cup\{r_k\}\\
&=N_0\cup\bigcup_{j=1}^{k-1}N_j\cup\{r_1,\dots,r_k\},\\
D_k
&=V_k\setminus\{r_k\}
=N_k\cup V_{k+1}.
\end{aligned}
\]
The set $C_k$ is ancestral. Indeed, $V_k$ contains every descendant of each of its nodes, so its complement is ancestral, and all ancestors of $r_k$ lie outside $V_k$ by construction. Moreover, for every $u\in R_{k+1}$,
\begin{equation}\label{eq:ideal-path-avoids-descendants}
C_k\cap\De(u)=\emptyset.
\end{equation}
This follows because $\De(u)\subseteq V_k$ and $r_k$ has no ancestor in $V_k$.

We claim that screening the state
\[
\bigl(\{r_1,\dots,r_k\},C_k,D_k\bigr)
\]
gives $N_{\cur}=N_k$ and $A_{\cur}=V_{k+1}$.

First, consider $i\in N_k$. By construction, $i\notin R$, and every root-cause ancestor of $i$ belongs to $C_k$. Since $C_k$ is ancestral, Proposition~\ref{prop:nonRC-linear1}, applied with $J=\{i\}$, gives
\[
X_i^I=G_{i\mid C_k}(X_{C_k}^I,\err_{H_i}^I),
\qquad
H_i=(\An(i)\cup\{i\})\setminus C_k,
\]
where $G_{i\mid C_k}$ is the same structural function as in the observational model. Lemma~\ref{lem:ancestral-block-regression} identifies this function as
\[
G_{i\mid C_k}(x_{C_k},e_{H_i})
=
\beta_{i\mid C_k}^{\top}x_{C_k}
+\iota_{i\mid C_k}(e_{H_i}).
\]
Consequently,
\[
\begin{aligned}
M_{i\mid C_k}
&=\E\!\left[X_i^I-\beta_{i\mid C_k}^{\top}X_{C_k}^I\right]\\
&=\E[\iota_{i\mid C_k}(\err_{H_i}^I)]\\
&=0,
\end{aligned}
\]
where the last equality follows from the identical noise distributions in the two regimes and the zero-mean conclusion of the lemma.

Next, consider $i\in V_{k+1}$. If $i\in R$, Assumption~\ref{ass:RCalwaysAberrant-linear} gives $M_{i\mid C_k}\neq0$. Otherwise, there exists $u\in R_{k+1}\cap\An(i)$. By~\eqref{eq:ideal-path-avoids-descendants}, $C_k\cap\De(u)=\emptyset$, so Assumption~\ref{ass:nonRC-linear} gives $M_{i\mid C_k}\neq0$. This proves the screening claim.

The state $(\{r_1\},C_1,D_1)$ belongs to the initial layer $\mathcal F_1$. For each $k<K$, the screening claim gives $N_{\cur}=N_k$ and $A_{\cur}=V_{k+1}$. Since $r_{k+1}\in V_{k+1}$, the algorithm generates the next state
\[
\bigl(\{r_1,\dots,r_{k+1}\},C_{k+1},D_{k+1}\bigr).
\]
Thus the required path exists by induction. At level $K$, we have $V_{K+1}=\emptyset$ and $D_K=N_K$, so the state either has no response variables or has zero residual means for all response variables.

If $K<p$, level $K$ is processed by the algorithm. Since no earlier level can terminate and every terminal state at level $K$ has candidate set $R$, the breadth-first search returns exactly $R$. If $K=p$, every processed level is below $K$, so no state terminates within the loop. The final return is then $[p]=R$.

Finally, there are at most $|A|^\ell$ states at level $\ell$, since each state is generated by a sequence of $\ell$ candidate additions from the initial set $A$. Each state requires at most $|A|$ scalar residual screenings. The algorithm stops by level $K$ when $K<p$ and processes no level above $K$ when $K=p$. Including the initial marginal screenings, the total number of screenings is therefore bounded by
\[
p+\sum_{\ell=1}^{K}|A|^{\ell+1}
\leq p+2|A|^{K+1}
=
\mathcal O\!\left(p+|A|^{K+1}\right)
=
\mathcal O(p^{K+1}),
\]
where $|A|\geq2$ in the case under consideration. The initial empty and singleton cases require only $p$ marginal screenings.
\end{proof}

\subsection{Proof of Proposition~\ref{prop:measure-zero}}\label{app:proof:prop:measure-zero}

\begin{proposition}[\cite{mityagin2015zero}]
\label{prop:analytic-zero-set}
Let $A(x)$ be a real analytic function on a connected open domain
$U\subseteq\mathbb{R}^d$.
If $A$ is not identically zero, then its zero set
\begin{equation}
    F(A):=\{x\in U:A(x)=0\}
\end{equation}
has Lebesgue measure zero, i.e.,
$\mathrm{mes}_d(F(A))=0$.
\end{proposition}

Since every polynomial is real analytic,
Proposition~\ref{prop:analytic-zero-set} implies, in particular, that the
zero set of any nonzero polynomial on $\bbR^d$ has Lebesgue measure zero.

\begin{proof}[Proof of Proposition~\ref{prop:measure-zero}]
We fix the DAG $G=(V,E)$, equivalently the support pattern of $B$, while allowing the nonzero edge coefficients, noise variances, intervention effects, and intervention strength to vary. We also fix the nonempty root-cause support
$R\subseteq V$. Thus, all ancestor and descendant relations used below are
fixed by $G$. We use the standing convention $b=\mathbf{0}_p$
in~\eqref{eq:linearSEMobsint}.

Write $\bbR_*:=\bbR\setminus\{0\}$, and fix arbitrary orderings of $E$
and $R$. For
\[
    u=(u_{ji}:i\to j\in E)\in\bbR_*^{|E|},
\]
define $B(u)$ by
\[
    B(u)_{ji}
    =
    \begin{cases}
        u_{ji}, & i\to j\in E,\\
        0, & i\to j\notin E.
    \end{cases}
\]
For $d\in\bbR_{>0}^p$, let
\[
    D(d):=\operatorname{diag}(d).
\]
For $\delta^R\in\bbR_*^{|R|}$, let
$\delta(\delta^R)\in\bbR^p$ be the vector whose restriction to $R$ is
$\delta^R$ and whose remaining entries are zero.

The parameter space corresponding to the fixed pair $(E,R)$ is
\[
    \Theta_{E,R}
    :=
    \bbR_*^{|E|}
    \times
    \bbR_{>0}^p
    \times
    \bbR_*^{|R|}
    \times
    \bbR
    \subseteq
    \bbR^q,
    \qquad
    q:=|E|+p+|R|+1,
\]
where the last coordinate is the intervention strength $\rho$.
Lebesgue measure on $\Theta_{E,R}$ is understood as the restriction of
$q$-dimensional Lebesgue measure. If $\rho$ is instead fixed at any
nonzero value, its coordinate may be omitted, and the same proof applies.

For $\theta=(u,d,\delta^R,\rho)\in\bbR^q$, define
\[
    H(u):=(I-B(u))^{-1},
    \qquad
    h(\theta):=H(u)\delta(\delta^R),
    \qquad
    \Sigma(\theta):=H(u)D(d)H(u)^\top.
\]
Since $E$ encodes a DAG, $B(u)^p=0$ for every
$u\in\bbR^{|E|}$. Therefore,
\[
    H(u)
    =
    I+B(u)+\cdots+B(u)^{p-1}.
\]
Consequently, every entry of $H(u)$, $h(\theta)$, and
$\Sigma(\theta)$ is a polynomial in the ambient coordinates $\theta$.
Under~\eqref{eq:linearSEMobsint},
\[
    \mu_X=\mathbf{0}_p,
    \qquad
    \mu_{X^I}=\rho h(\theta),
    \qquad
    \Cov(X)=\Sigma(\theta).
\]

For each $j\in[p]$, define
\[
    P_j(\theta):=\rho h_j(\theta).
\]
Then $P_j$ is a polynomial on $\bbR^q$, and
\[
    (\mu_{X^I})_j-(\mu_X)_j=0
    \quad\Longleftrightarrow\quad
    P_j(\theta)=0.
\]

Next, for $j\in[p]$ and a nonempty set
$C\subseteq[p]\setminus\{j\}$, define
\begin{align}
    Q_{j,C}(\theta)
    :={}&
    \rho\Bigl\{
        \det\!\bigl(\Sigma_{CC}(\theta)\bigr)h_j(\theta)
        -
        \Sigma_{jC}(\theta)
        \operatorname{adj}\!\bigl(\Sigma_{CC}(\theta)\bigr)
        h_C(\theta)
    \Bigr\}.
    \label{eq:proof:measure-zero:polynomial}
\end{align}
The determinant and adjugate are polynomial functions of the matrix
entries, so $Q_{j,C}$ is also a polynomial on $\bbR^q$.

For $\theta\in\Theta_{E,R}$, we have $D(d)\succ0$ and $H(u)$ is
invertible. Hence,
\[
    \Sigma(\theta)\succ0
    \quad\text{and}\quad
    \det\!\bigl(\Sigma_{CC}(\theta)\bigr)>0.
\]
Since
$\beta_{j\mid C}=\Sigma_{CC}^{-1}\Sigma_{Cj}$, it follows that
\begin{align}
    M_{j\mid C}
    &=
    \rho\left\{
        h_j(\theta)
        -
        \Sigma_{jC}(\theta)
        \Sigma_{CC}(\theta)^{-1}
        h_C(\theta)
    \right\}
    \notag\\
    &=
    \frac{Q_{j,C}(\theta)}
    {\det\!\bigl(\Sigma_{CC}(\theta)\bigr)}.
    \label{eq:proof:measure-zero:residual}
\end{align}
Therefore, on $\Theta_{E,R}$,
\[
    M_{j\mid C}=0
    \quad\Longleftrightarrow\quad
    Q_{j,C}(\theta)=0.
\]

We now verify that every polynomial whose zero set can correspond to a
violation of Assumptions~\ref{ass:RCalwaysAberrant-linear} and
\ref{ass:nonRC-linear} is nonzero. Since these polynomials are defined on
the full ambient space $\bbR^q$, it suffices to evaluate each one at a
single point of $\bbR^q$. Such a witness point need not belong to
$\Theta_{E,R}$; in particular, coordinates required to be nonzero in
$\Theta_{E,R}$ may be set to zero when verifying that an ambient
polynomial is not identically zero. Let $e_j$ denote the $j$th standard
basis vector in $\bbR^p$.

\begin{enumerate}[label=(\roman*)]
    \item
    Let $r\in R$. Set $B=0$, $D=I_p$, $\delta=e_r$, and $\rho=1$.
    Then $h=e_r$, and hence
    \[
        P_r=1.
    \]
    Therefore, $P_r$ is not identically zero.

    \item
    Let $j\notin R$ satisfy
    $\An(j)\cap R\neq\emptyset$. Choose
    $k\in\An(j)\cap R$ and a directed path
    \[
        k=v_0\to v_1\to\cdots\to v_m=j.
    \]
    Set
    \[
        B_{v_\ell v_{\ell-1}}=1,
        \qquad \ell=1,\ldots,m,
    \]
    and set every other entry of $B$ equal to zero. Also take
    $D=I_p$, $\delta=e_k$, and $\rho=1$. Then
    \[
        B^\ell e_k=e_{v_\ell},
        \qquad \ell=0,\ldots,m,
    \]
    and therefore
    \[
        h=(I-B)^{-1}e_k
        =e_{v_0}+e_{v_1}+\cdots+e_{v_m}.
    \]
    In particular, $P_j=h_j=1$, so $P_j$ is not identically zero.

    \item
    Let $r\in R$ and let
    $\emptyset\neq C\subseteq[p]\setminus\{r\}$. Set
    $B=0$, $D=I_p$, $\delta=e_r$, and $\rho=1$. Then
    \[
        \Sigma=I_p,
        \qquad
        h=e_r,
        \qquad
        \Sigma_{rC}=0,
        \qquad
        h_C=0.
    \]
    It follows from~\eqref{eq:proof:measure-zero:polynomial} that
    \[
        Q_{r,C}=1.
    \]
    Therefore, $Q_{r,C}$ is not identically zero.

    \item
    Let $j\notin R$, and suppose that a nonempty set
    $C\subseteq[p]\setminus\{j\}$ satisfies
    \[
        C\cap\De(k)=\emptyset
        \quad\text{for some }k\in\An(j)\cap R.
    \]
    Choose a directed path
    \[
        k=v_0\to v_1\to\cdots\to v_m=j
    \]
    and use the same path-only construction as in part~(ii): set the
    coefficients along this path equal to one, set all other entries of
    $B$ equal to zero, and take $D=I_p$, $\delta=e_k$, and $\rho=1$.

    By the convention that a node is its own descendant, every path
    vertex $v_0,\ldots,v_m$ belongs to $\De(k)$. Hence, $C$ contains
    no path vertex. Under the path-only construction, every variable
    indexed by $C$ is isolated from the path, and therefore
    \[
        \Sigma_{CC}=I_{|C|},
        \qquad
        \Sigma_{jC}=0,
        \qquad
        h_j=1.
    \]
    It follows that
    \[
        Q_{j,C}=1,
    \]
    so $Q_{j,C}$ is not identically zero.
\end{enumerate}

For $j\notin R$, define the finite collection
\[
    \mathcal C_j
    :=
    \left\{
        \emptyset\neq C\subseteq[p]\setminus\{j\}:
        C\cap\De(k)=\emptyset
        \text{ for some }k\in\An(j)\cap R
    \right\}.
\]
For any polynomial $f$ on $\bbR^q$, also write
\[
    Z_{\Theta}(f)
    :=
    \{\theta\in\Theta_{E,R}:f(\theta)=0\}.
\]

Let $\mathcal V_{E,R}\subseteq\Theta_{E,R}$ denote the set of parameters
for which at least one of Assumptions~\ref{ass:RCalwaysAberrant-linear}
and~\ref{ass:nonRC-linear} fails. By the definitions of the assumptions
and by~\eqref{eq:proof:measure-zero:residual},
\begin{align*}
    \mathcal V_{E,R}
    \subseteq{}&
    \bigcup_{r\in R}
    Z_{\Theta}(P_r)
    \,\cup\!
    \bigcup_{\substack{j\notin R\\
                       \An(j)\cap R\neq\emptyset}}
    Z_{\Theta}(P_j)
    \\
    &\cup\!
    \bigcup_{r\in R}
    \bigcup_{\emptyset\neq C\subseteq[p]\setminus\{r\}}
    Z_{\Theta}(Q_{r,C})
    \,\cup\!
    \bigcup_{\substack{j\notin R\\
                       \An(j)\cap R\neq\emptyset}}
    \bigcup_{C\in\mathcal C_j}
    Z_{\Theta}(Q_{j,C}).
\end{align*}
Each polynomial appearing in this finite union is nonzero by
parts~(i)--(iv). Since $\bbR^q$ is a connected open domain,
Proposition~\ref{prop:analytic-zero-set}, applied on $\bbR^q$, implies
that the zero set of each such polynomial in $\bbR^q$ has Lebesgue measure
zero. Its intersection with $\Theta_{E,R}$ therefore also has Lebesgue
measure zero. Finally, a finite union of Lebesgue-null sets is
Lebesgue-null. Hence, $\mathcal V_{E,R}$ has Lebesgue measure zero, which
completes the proof.
\end{proof}

\subsection{Proof of Proposition~\ref{prop:greedy-prescreen}}

\begin{proof}[Proof of Proposition~\ref{prop:greedy-prescreen}]
Under Assumption~\ref{ass:RCalwaysAberrant-linear}, every root cause is initially in $A$ and cannot be screened out during the greedy procedure. Thus, each root cause is either added to $R_{\mathrm{greedy}}$ or remains in the response set. Since the procedure terminates only when the response set is empty, we have $R\subseteq R_{\mathrm{greedy}}\subseteq A$.

Under both assumptions, the proof of Theorem~\ref{thm:validity-multiRCD-linear} constructs a successful search path that adds only the true root causes. Since $R\subseteq R_{\mathrm{greedy}}$, restricting candidate additions to $R_{\mathrm{greedy}}$ preserves this path. Its conditioning and response sets are unchanged because the restricted search starts from the original sets $N$ and $A$ and retains all variables for regression and screening. Moreover, Assumption~\ref{ass:RCalwaysAberrant-linear} guarantees that every terminal candidate set contains $R$. For $K<p$, a terminal state with exactly $K$ candidates therefore remains available, and no state with fewer candidates can terminate. The breadth-first search consequently returns exactly $R$. If $K=p$, then $R_{\mathrm{greedy}}=[p]$, so the restricted search coincides with Algorithm~\ref{alg:RCD_resi_multirc} and its final return is correct. The initial empty and singleton cases are also unchanged.

For the computational bound, the greedy stage has $|R_{\mathrm{greedy}}|$ iterations. An iteration with $d$ remaining response variables evaluates $d$ candidates and checks $d-1$ residual means for each candidate. Since $d\leq|A|$, the greedy stage requires at most $|R_{\mathrm{greedy}}|\,|A|(|A|-1)$ scalar residual screenings.

The subsequent restricted search has at most $|R_{\mathrm{greedy}}|^\ell$ states at level $\ell$, each requiring at most $|A|$ residual checks. It processes no level above $K$, so its screening count is at most $|A|\sum_{\ell=1}^{K}|R_{\mathrm{greedy}}|^\ell=\mathcal O(|A|\,|R_{\mathrm{greedy}}|^K)$ when $|R_{\mathrm{greedy}}|\geq2$. If $|R_{\mathrm{greedy}}|=1$, then $K=1$ and the same bound holds. Including the initial marginal screening gives the total bound $\mathcal O\!\left(p+|R_{\mathrm{greedy}}|\,|A|^2+|A|\,|R_{\mathrm{greedy}}|^K\right)$.

Finally, for $K\geq2$, the inequalities $|R_{\mathrm{greedy}}|\leq|A|\leq p$ give the worst-case bound $\mathcal O(p^{K+1})$. For $K=1$, write $R=\{r\}$. The successful path in the proof of Theorem~\ref{thm:validity-multiRCD-linear} shows that adding $r$ to $N$ screens out all $|A|-1$ other aberrant variables. Any other candidate cannot screen out $r$ and therefore explains at most $|A|-2$ variables. Hence the greedy procedure adds $r$ first and terminates with $R_{\mathrm{greedy}}=\{r\}$. The total bound becomes $\mathcal O(p+|A|^2)$, which is again $\mathcal O(p^{K+1})$.
\end{proof}

\subsection{Proof of Proposition~\ref{prop:standardized-residual-rate}}\label{app:proof:prop:residual-rate}

Let \[
h=(I-B)^{-1}\delta,
\qquad
\mu_{X^I}-\mu_X=\rho h,
\]
and define
\[
b_{n,\rho}=\frac{|\rho|}{\sqrt{1+\rho^2/n}}.
\]
For $i\notin C$, let
\[
\beta_{i\mid C}=\Sigma_{CC}^{-1}\Sigma_{Ci},
\qquad
\sigma^2_{i\mid C}=\Sigma_{ii}-\Sigma_{iC}\Sigma_{CC}^{-1}\Sigma_{Ci},
\]
and
\[
a_{i\mid C}=h_i-\beta_{i\mid C}^{\mathsf T}h_C.
\]
The population interventional residual mean is then
\[
r_{i\mid C}=\rho a_{i\mid C}.
\]
For $C=\varnothing$, use $a_{i\mid\varnothing}=h_i$ and $\sigma^2_{i\mid\varnothing}=\Sigma_{ii}$.

Because $p$ is fixed, the index collection
\[
\cI=\{(i,C):i\in[p],\ C\subseteq[p]\setminus\{i\}\}
\]
is finite. This finiteness is used when passing from pointwise residual bounds to simultaneous screening over all variables and conditioning sets.

\begin{proposition}[Standardized-residual rate]
Suppose $\E[|\err_j|^4]<\infty$ for every $j\in[p]$. For every fixed $(i,C)\in\cI$, the following hold as $n,|\rho|\to\infty$:
\begin{enumerate}[label=(\roman*)]
    \item If $r_{i\mid C}=0$, then $\wh M_{i\mid C}=\Op(1)$.
    \item If $r_{i\mid C}\ne0$, then there is a constant $c_{i,C}>0$, independent of $(n,\rho)$, such that
    \[
    \frac{\wh M_{i\mid C}}{b_{n,\rho}}\ge c_{i,C}+\op(1).
    \]
\end{enumerate}
\end{proposition}

\begin{proof}[Proof of Proposition~\ref{prop:standardized-residual-rate}]
We work on the event $\whSigma\succ0$, whose probability tends to one under the stated estimator convention.
We first consider nonempty $C$. Let
\[
Y^I=X^I-\mu_{X^I}.
\]
Under the mean-shift intervention, $Y^I$ has the same centered distribution as $X-\mu_X$. Consequently,
\[
e_{i\mid C}=Y^I_i-\beta_{i\mid C}^{\mathsf T}Y^I_C
\]
is $\Op(1)$, has mean zero, and has variance $\sigma^2_{i\mid C}>0$.

Finite fourth moments and fixed $p$ give root-$n$ consistency of the empirical mean and covariance estimators, and smoothness of the plug-in formulas near $\Sigma\succ0$ gives the corresponding rates for the regression estimates:
\[
\begin{split}
\wh\mu_X-\mu_X&=\Op(n^{-1/2}),\\
\wh\Sigma-\Sigma&=\Op(n^{-1/2}),\\
\wh\beta_{i\mid C}-\beta_{i\mid C}&=\Op(n^{-1/2}),\\
\wh\sigma^2_{i\mid C}-\sigma^2_{i\mid C}&=\Op(n^{-1/2}).
\end{split}
\]
All vector and matrix rates here are in any fixed finite-dimensional norm. Expanding the fitted residual around the population regression parameters yields
\begin{equation}
\label{eq:residual-expansion}
\wh r_{i\mid C}
=\rho a_{i\mid C}+e_{i\mid C}
+\Op\!\left(\frac{1+|\rho|\|h_C\|}{\sqrt n}\right).
\end{equation}

Set
\[
\lambda_{n,\rho}=\frac{\rho^2}{n},
\qquad
q_C=h_C^{\mathsf T}\Sigma_{CC}^{-1}h_C\ge0.
\]
Since
\[
X^I_C-\wh\mu_{X,C}
=\rho h_C+Y^I_C+\Op(n^{-1/2}),
\]
the quadratic term in the estimated standard error satisfies
\[
\begin{split}
\frac{1}{n}
(X^I_C-\wh\mu_{X,C})^{\mathsf T}
\wh\Sigma_{CC}^{-1}
(X^I_C-\wh\mu_{X,C})
&=\lambda_{n,\rho}q_C
+\op\!\left(1+\lambda_{n,\rho}q_C\right).
\end{split}
\]
Indeed, the cross term is $\Op(|\rho|/n)$ and the covariance-estimation term is $\Op(\rho^2/n^{3/2})$; both are negligible relative to $1+\lambda_{n,\rho}q_C$. When $q_C=0$, positive definiteness of $\Sigma_{CC}$ implies $h_C=0$, so all terms containing $\rho h_C$ vanish. It follows that
\begin{equation}
\label{eq:nu-expansion}
\wh\nu_{i\mid C}^2
=\sigma^2_{i\mid C}
\{1+\lambda_{n,\rho}q_C\}
\{1+\op(1)\}.
\end{equation}

If $r_{i\mid C}=0$, then $a_{i\mid C}=0$. Equations \eqref{eq:residual-expansion}--\eqref{eq:nu-expansion} give
\[
|\wh r_{i\mid C}|
=\Op\!\left(\sqrt{1+\lambda_{n,\rho}q_C}\right),
\qquad
\wh\nu_{i\mid C}
\asymp_p\sqrt{1+\lambda_{n,\rho}q_C},
\]
and hence $\wh M_{i\mid C}=\Op(1)$.

Suppose now that $r_{i\mid C}\ne0$, so $a_{i\mid C}\ne0$. Because the SEM and $\delta$ are fixed, \eqref{eq:residual-expansion} implies
\[
\frac{\wh r_{i\mid C}}{\rho}
=a_{i\mid C}
+\Op\!\left(\frac1{|\rho|}+\frac{1}{|\rho|\sqrt n}
+\frac{\|h_C\|}{\sqrt n}\right)
=a_{i\mid C}+\op(1).
\]
Combining this relative numerator approximation with \eqref{eq:nu-expansion} gives
\[
\frac{\wh M_{i\mid C}}{b_{n,\rho}}
=\frac{|a_{i\mid C}|\sqrt{1+\lambda_{n,\rho}}}
{\sigma_{i\mid C}\sqrt{1+\lambda_{n,\rho}q_C}}
\{1+\op(1)\}.
\]
This multiplicative approximation holds for every relative growth rate of $n$ and $|\rho|$, including $q_C=0$ and $\rho^2/n\to\infty$. For all $\lambda\ge0$,
\[
\frac{\sqrt{1+\lambda}}{\sqrt{1+\lambda q_C}}
\ge \frac{1}{\max\{1,\sqrt{q_C}\}}.
\]
Consequently, with probability tending to one,
\[
\frac{\wh M_{i\mid C}}{b_{n,\rho}}
\ge c_{i,C}:=
\frac{|a_{i\mid C}|}
{2\sigma_{i\mid C}\max\{1,\sqrt{q_C}\}}>0,
\]
which implies the stated lower bound.

For $C=\varnothing$, the statistic is the marginal absolute $z$-score, with numerator
\[
X^I_i-\wh\mu_{X,i}=\rho h_i+Y^I_i+\Op(n^{-1/2})
\]
and denominator $\sqrt{\wh\Sigma_{ii}}=\sqrt{\Sigma_{ii}}\{1+\op(1)\}$. If $h_i=0$, the statistic is $\Op(1)$. If $h_i\ne0$, division of the numerator by $\rho$ yields $h_i+\op(1)$, and hence
\[
\frac{\wh M_{i\mid\varnothing}}{b_{n,\rho}}
=\frac{|h_i|\sqrt{1+\lambda_{n,\rho}}}{\sqrt{\Sigma_{ii}}}
\{1+\op(1)\}.
\]
The same argument gives the desired lower bound with $c_{i,\varnothing}=|h_i|/(2\sqrt{\Sigma_{ii}})$.

\end{proof}

\subsection{Proof of Corollary~\ref{cor:standardized-residual-threshold}}\label{app:proof:cor:residual-threshold}
\begin{lemma}[Uniform finite-dimensional separation]
Suppose $\E[|\err_j|^4]<\infty$ for every $j\in[p]$. As $n,|\rho|\to\infty$, we have
\[
\begin{split}
    Z_0&:=\max_{(i,C)\in\cI:\,a_{i\mid C}=0}
             \wh M_{i\mid C}=\Op(1),\\
    Z_1&:=\min_{(i,C)\in\cI:\,a_{i\mid C}\ne0}
             \frac{\wh M_{i\mid C}}{b_{n,\rho}}
             \ge c_*+\op(1),
\end{split}
\]
for some constant $c_*>0$ independent of $(n,\rho)$. If there are no zero-residual pairs, define $Z_0=0$. The minimum defining $Z_1$ is taken over a nonempty set because $\delta\ne0$ and invertibility of $I-B$ imply $h\ne0$, so at least one marginal coefficient $a_{i\mid\varnothing}=h_i$ is nonzero.
\end{lemma}

\begin{proof}
The index set $\cI$ is finite.  Apply the preceding proposition to each
element and take the maximum over the zero-residual indices and the minimum
over the nonzero-residual indices.  For the latter, take
$c_*=\min c_{i,C}>0$ over the finite nonempty collection.
\end{proof}

\begin{corollary}[Uniform threshold consistency]
Suppose $\E[|\err_j|^4]<\infty$ for every $j\in[p]$. Let $\omega_{n,\rho}$ be a threshold sequence satisfying $\omega_{n,\rho}\to\infty$ and $\omega_{n,\rho}/b_{n,\rho}\to0$. Then, as $n,|\rho|\to\infty$,
\[
\bbP\!\left(
    \wh M_{i\mid C}>\omega_{n,\rho}
    \Longleftrightarrow
    r_{i\mid C}\ne0,
    \quad\text{for every }(i,C)\in\cI
\right)\longrightarrow1.
\]
\end{corollary}

\begin{proof}[Proof of Corollary~\ref{cor:standardized-residual-threshold}]
The probability of incorrectly flagging any zero-residual pair is bounded by
\[
    \bbP(Z_0>\omega_{n,\rho})\to0
\]
because $Z_0=\Op(1)$ and $\omega_{n,\rho}\to\infty$.  For every nonzero
pair, the uniform-separation lemma gives
\[
    \min_{a_{i\mid C}\ne0}\wh M_{i\mid C}
    \ge (c_*+\op(1))b_{n,\rho}.
\]
Since $\omega_{n,\rho}/b_{n,\rho}\to0$, the probability that this minimum
is at most $\omega_{n,\rho}$ tends to zero.  Intersecting the two events
proves the simultaneous equivalence.
\end{proof}

\subsection{Proof of Theorem~\ref{thm:plug_in_algo_consistent}}\label{app:proof:thm:plug_in_algo_consistent}
\begin{theorem}[Consistency of the plug-in algorithm]

Suppose Assumptions~\ref{ass:RCalwaysAberrant-linear} and~\ref{ass:nonRC-linear} hold and $\E[|\err_j|^4]<\infty$ for every $j\in[p]$.
If
$\omega_{n,\rho}\to\infty$ and
$\omega_{n,\rho}/b_{n,\rho}\to0$, then the output $\wh R$ of the plug-in
algorithm satisfies
\[
    \bbP(\wh R=R)\to1.
\]
\end{theorem}

\begin{proof}[Proof of Theorem~\ref{thm:plug_in_algo_consistent}]
Let $\mathcal E_{n,\rho}$ be the event in the uniform-threshold corollary.
On $\mathcal E_{n,\rho}$, every marginal screening decision and every
conditional residual-screening decision made by the sample algorithm agrees
with its population zero-versus-nonzero counterpart.  This holds not merely
along one path, but simultaneously for every state that the breadth-first
search could visit, because the corollary covers all $(i,C)\in\cI$.

Let $A$ denote the common initial aberrant set. Assumption~\ref{ass:RCalwaysAberrant-linear} gives $R\subseteq A$, and no terminal state can omit a root cause. If $|A|=1$, the sample algorithm immediately returns $A=R$. Otherwise, its frontiers agree with the corresponding population frontiers at every depth it examines. If $K<|A|$, Theorem~\ref{thm:validity-multiRCD-linear} supplies a terminal path with $K$ selections, which lies within the sample algorithm's loop. No earlier terminal state is possible, and every terminal state with $K$ selections has selected set $R$. If $K=|A|$, no terminal state can occur within the first $|A|-1$ depths, and the final return of $A$ is again exactly $R$.

Hence
\[
    \bbP(\wh R=R)
    \ge \bbP(\mathcal E_{n,\rho})\longrightarrow1.
\]
\end{proof}

\subsection{Proof of Theorem~\ref{thm:score_algo_consistent}}\label{app:proof:thm:score_algo_consistent}
For a nonempty threshold collection $\Omega_{n,\rho}$, write
\[
\omega_-=\min_{\omega\in\Omega_{n,\rho}}\omega,
\qquad
\omega_+=\max_{\omega\in\Omega_{n,\rho}}\omega.
\]

\begin{lemma}[Structure of shortest terminal paths] \label{app:lemma:shortTeminal}
Under Assumptions~\ref{ass:RCalwaysAberrant-linear}--\ref{ass:nonRC-linear}, on the event that every residual is classified according to its population zero-versus-nonzero status, every shortest terminal path has length $K=|R|$ and its selected root set is exactly $R$.
\end{lemma}

\begin{proof}[Proof of Lemma~\ref{app:lemma:shortTeminal}]
By the root-cause aberrancy assumption, a root cause cannot enter a normal set before it is selected. Thus every terminal path must select every element of $R$, and consequently has length at least $K$.

The ancestral-path construction in the proof of Theorem~\ref{thm:validity-multiRCD-linear} gives a path selecting the true root causes whose remaining variables are all normal after $K$ selections. The scoring algorithm processes that depth, including when $K=|A|$. In the latter case the remaining test set is empty. Hence the shortest terminal length is $K$. Any terminal path of length $K$ contains all $K$ root causes and therefore has selected set exactly $R$.
\end{proof}

\begin{theorem}[Asymptotic ranking validity of the new scores]
Suppose Assumptions~\ref{ass:RCalwaysAberrant-linear} and~\ref{ass:nonRC-linear} hold and $\E[|\err_j|^4]<\infty$ for every $j\in[p]$.
Let $\Omega_{n,\rho}$ be nonempty and finite, consist of positive thresholds, and satisfy
\[
\omega_-\to\infty,
\qquad
\frac{\omega_+}{b_{n,\rho}}\to0.
\]
For either the relative-separation local score or the threshold-margin local score, including the boundary convention for empty normal sets, the final scores $\wh S^{\rm rc}_1,\ldots,\wh S^{\rm rc}_p$ satisfy
\[
\bbP\!\left(
\min_{i\in R}\wh S^{\rm rc}_i
>
\max_{i\notin R}\wh S^{\rm rc}_i
\right)\longrightarrow1.
\]
If $R=[p]$, use the convention that the maximum over the empty set is $-\infty$.
\end{theorem}

\begin{proof}[Proof of Theorem~\ref{thm:score_algo_consistent}]
Define
\[
\mathcal E^\Omega_{n,\rho}
=\{Z_0<\omega_-\}
\cap
\{b_{n,\rho}Z_1>\omega_+\}.
\]
The uniform-separation lemma and the assumptions on $\omega_-$ and $\omega_+$ imply $\bbP(\mathcal E^\Omega_{n,\rho})\to1$. On this event, every zero residual is below every threshold in $\Omega_{n,\rho}$ and every nonzero residual is above every threshold. Thus all thresholds generate exactly the population zero-versus-nonzero search decisions.

By the shortest-path lemma, every scored shortest terminal path has selected set $R$. Consider any step $t$ on any such path. The candidate residual
\[
\wh M_{r_t\mid C_t\setminus\{r_t\}}
\]
has nonzero population mean by the root-cause aberrancy assumption. Every statistic indexed by $A_t$ also has nonzero population residual mean by the definition of $A_t$, whereas every statistic indexed by $N_t$ has zero population residual mean. Since there are only finitely many variables, conditioning sets, paths, and path steps for fixed $p$, there is a constant $c>0$ such that, with probability tending to one, simultaneously over all of them,
\[
\begin{split}
L_t&:=
\min\left\{
\min_{j\in A_t}\wh M_{j\mid C_t},
\wh M_{r_t\mid C_t\setminus\{r_t\}}
\right\}
\ge c b_{n,\rho},\\
U_t&:=\max_{j\in N_t}\wh M_{j\mid C_t}=\Op(1).
\end{split}
\]
The minimum over an empty $A_t$ is $+\infty$, and we set $U_t=0$ when $N_t=\varnothing$. We may take $U_*=Z_0=\Op(1)$, which bounds every normal-side statistic on $\mathcal E^\Omega_{n,\rho}$.

For the relative-separation score, if $N_t\ne\varnothing$,
\[
G_t^{\rm relative}
\ge \frac{c b_{n,\rho}-U_*}{U_*\vee1}
\xrightarrow{p}+\infty.
\]
If $N_t=\varnothing$, the boundary convention gives
\[
G_t^{\rm relative}
=\left[\frac{L_t-\omega}{\omega}\right]_+
\ge \frac{c b_{n,\rho}}{\omega_+}-1
\xrightarrow{p}+\infty.
\]

For the threshold-margin score, the aberrant-side margin obeys
\[
\frac{L_t}{\omega}-1
\ge\frac{c b_{n,\rho}}{\omega_+}-1
\xrightarrow{p}+\infty.
\]
When $N_t\ne\varnothing$, the normal-side margin satisfies
\[
\frac{\omega}{U_t\vee1}-1
\ge\frac{\omega_-}{U_*\vee1}-1
\xrightarrow{p}+\infty.
\]
When $N_t=\varnothing$, the boundary score is again $[(L_t-\omega)/\omega]_+\to_p+\infty$. These arguments also cover the final step $A_t=\varnothing$, because the candidate residual remains in $L_t$.

Consequently, for either local score, the minimum local score along every shortest terminal path tends to $+\infty$ in probability. Every root cause therefore has a positive path-based score tending to infinity in probability. On the same event, every variable that is not a root cause has path-based score zero because it appears in no shortest terminal path. The final tie-breaking step applies positive adjustments only to tied positive scores and preserves the ordering of unequal scores, so these conclusions remain valid before fallback scoring.

The fallback procedure leaves all positive root-cause scores unchanged. If there are non-root-causes, each receives at most
\[
\frac12\min_{r\in R}\wh S^{\rm rc}_r
\]
because its fallback weight is at most one. Therefore, on an event whose probability tends to one,
\[
\min_{r\in R}\wh S^{\rm rc}_r
>\max_{j\notin R}\wh S^{\rm rc}_j,
\]
which proves the result.
\end{proof}

\subsection{Proof of Theorem~\ref{thm:score-prescreen-consistent}}
\begin{proof}[Proof of Theorem~\ref{thm:score-prescreen-consistent}]
Let $\mathcal E_{n,\rho}$ be the event that
\[
\whM_{i\mid C}>\omega
\quad\Longleftrightarrow\quad
r_{i\mid C}\neq0
\]
simultaneously for all $i\in[p]$, $C\subseteq[p]\setminus\{i\}$, and $\omega\in\Omega_{n,\rho}$. Applying Corollary~\ref{cor:standardized-residual-threshold} at the smallest and largest thresholds in $\Omega_{n,\rho}$ gives $\bbP(\mathcal E_{n,\rho})\to1$.

On $\mathcal E_{n,\rho}$, Assumption~\ref{ass:RCalwaysAberrant-linear} prevents any root cause from being screened out during greedy pre-screening. Since the greedy procedure continues until every initially aberrant variable has either been selected or screened out, we have $R\subseteq\widehat R_{\mathrm{greedy}}(\omega)$ for every $\omega\in\Omega_{n,\rho}$.

Fix such a threshold. On $\mathcal E_{n,\rho}$, all screening decisions agree with their population counterparts. The population recovery argument in Theorem~\ref{thm:validity-multiRCD-linear} therefore guarantees a terminal path whose candidate root-cause set is exactly $R$. Moreover, every terminal path must contain all root causes, since none can be screened out. Consequently, the shortest terminal paths in Algorithm~\ref{alg:RCD_resi_multirc_score} have length $K$ and candidate root-cause set $R$.

Every such path remains available after pre-screening because all its candidate additions belong to $\widehat R_{\mathrm{greedy}}(\omega)$. Its conditioning sets, response sets, and residual statistics are unchanged because pre-screening restricts only candidate additions and retains all variables for regression and residual screening. The search depth $|\widehat R_{\mathrm{greedy}}(\omega)|\ge K$ also permits these paths. Since restricting candidate additions creates no new paths, the restricted and unrestricted searches have exactly the same shortest terminal paths.

Thus, on $\mathcal E_{n,\rho}$, the two algorithms produce the same main scores and retained local scores after aggregation over paths and thresholds. Using the same random draws for final tie-breaking, they also produce the same final scores after fallback scoring. Since $\bbP(\mathcal E_{n,\rho})\to1$, the ranking consistency established in Theorem~\ref{thm:score_algo_consistent} implies the claimed result.
\end{proof}

\section{Additional experimental details and results}\label{app:expt}
\subsection{Rescaling the simulation models}
\label{app:simulation-rescaling}

We describe the rescaling used to generate the linear SEMs in Section~\ref{sec:expt:simu}. Let $W$ denote the initial strictly lower-triangular weight matrix. Following the internally standardized construction of \citet{ormaniec2025standardizing}, we recursively define
\[
\widetilde X_j
\leftarrow
\frac{\sum_{\ell<j}W_{j\ell}\widetilde X_\ell+\eta_j}{\tau_j},
\qquad
\tau_j^2
=
1+\Var\!\left(\sum_{\ell<j}W_{j\ell}\widetilde X_\ell\right),
\]
where $\eta_1,\ldots,\eta_p$ are independent standard Gaussian noises. This gives $\Var(\widetilde X_j)=1$ for every $j$, including source nodes, for which $\tau_j=1$.

We then independently sample $v_j\sim U(5,20)$ and rescale each centered variable by $\sqrt{v_j}$. The resulting structural coefficients and noise variances are
\[
B_{j\ell}
=
\sqrt{\frac{v_j}{v_\ell}}\frac{W_{j\ell}}{\tau_j},
\qquad
D_{jj}
=
\frac{v_j}{\tau_j^2}.
\]
These rescalings preserve the graph and give marginal variances $\Var(X_j)=v_j$. Adding the structural intercepts $b_j\sim U(-10,10)$ changes only the means and therefore preserves these marginal variances. The variables and their corresponding parameters are then randomly permuted as described in the main text.

\subsection{Computation time}\label{app:computation-time}

We compare the computation times of the proposed methods with and without greedy pre-screening under the settings in Section~\ref{sec:expt:simu}. Each setting includes $100$ SEMs and ten interventional cases per SEM. For each case, we record the wall-clock time for jointly computing the relative-separation and threshold-based scores over all thresholds. 

\begin{figure}[htbp]
    \centering
    \includegraphics[width=\textwidth]{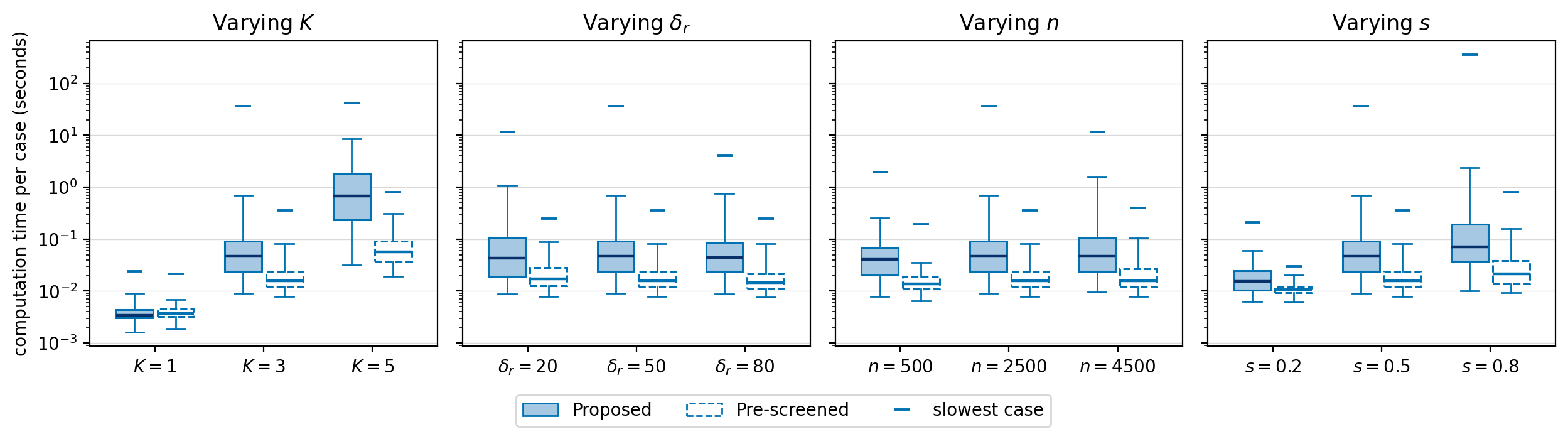}
    \caption{Computation time per interventional case for $p=20$, with and without greedy pre-screening. From left to right, panels vary $K$, $\rho$ (labeled $\delta_r$), $n$, and $s$, with other parameters fixed at their baseline values. The vertical axis is logarithmic. Boxes show the interquartile range and median, whiskers indicate the 2.5th and 97.5th percentiles, and separate horizontal markers indicate the slowest case.}
    \label{fig:computation-time}
\end{figure}

Figure~\ref{fig:computation-time} shows that greedy pre-screening substantially reduces computation in the multiple-root-cause settings, particularly when $K=5$, and markedly reduces the time required for the slowest cases. When $K=1$, the two procedures have comparable computation times.

\end{document}